\documentclass[twocolumn, 10pt]{IEEEtran}
\usepackage[breaklinks]{hyperref}  
\usepackage{makecell} 
\usepackage{graphicx}
\usepackage{amssymb}
\usepackage{mathtools}
\usepackage{cite}
\usepackage{stfloats}
\usepackage{epstopdf}
\usepackage{psfrag}
\usepackage[mathscr]{euscript}
\usepackage{acronym}  
\usepackage{booktabs}
\usepackage[table]{xcolor}
\usepackage{tikz}
\usepackage{url}
\usepackage{algorithm}
\usepackage[noend]{algpseudocode}
\usepackage{bbm, dsfont}
\usepackage{subcaption}
\usepackage{dsfont}
\usepackage{bbm}

\acrodef{BS}{base station}
\acrodef{EC}{edge computing}
\acrodef{RL}{reinforcement learning}
\acrodef{UE}{user equipment}
\acrodef{LoS}{line-of-sight}
\acrodef{NLoS}{non-line-of-sight}
\acrodef{UDN}{ultra-dense network}

\acrodef{PPP}{Poisson point process}
\acrodefplural{PPP}[PPPs]{Poisson point processes}

\acrodef{PDF}{probability density function}
\acrodef{CCDF}{complementary cumulative distribution function}
\acrodef{SIR}{signal-to-interference ratio}
\acrodef{SINR}{signal-to-interference-plus-noise ratio}
\acrodef{PGFL}{probability generating functional}
\acrodef{ASE}{area spectral efficiency}

\acrodef{QoS}{quality of service}
\acrodef{HetNet}{heterogeneous network}

\acrodef{CSI}{channel state information}
\acrodef{RF}{radio frequency}
\acrodef{QoS}{quality-of-service}

\acrodef{C-RAN}{Cloud-Radio Access Network}

\acrodef{3GPP}{third generation partnership project}
\acrodef{CoMP}{coordinated multi-point}
\acrodef{JT}{joint transmission}
\acrodef{5G}{fifth-generation}
\acrodef{CoMPJT}{\ac{CoMP} based joint transmission}
\acrodef{DPS}{dynamic transmission point selection}

\usepackage{color}
\usepackage{dsfont}
\usepackage{bbm}

\newcommand{\Ri}[1]{r_{#1}}

\newcommand{\AngToDist}[1]{\frac{180}{\pi}\text{arctan}\left(\frac{\ell}{\Ri{i}}\right)}

\renewcommand\IEEEkeywordsname{Keywords}

\newcommand{\red}[1]{{\textcolor[rgb]{0,0,0}{#1}}}
\newcommand{\blue}[1]{{\textcolor[rgb]{0,0,0}{#1}}}
\newcommand{\rblue}[1]{{\textcolor[rgb]{0,0,0}{#1}}} 

\makeatletter
\newcommand{\algmultiline}[1]{%
  \parbox[t]{\dimexpr\linewidth-\ALG@thistlm\relax}{#1\strut}%
}
\makeatother

\makeatletter
\algdef{S}[FOR]{ForML}[1]{%
  \algorithmicfor\ %
  \sbox0{\algorithmicfor\ }%
  \parbox[t]{\dimexpr\linewidth-\ALG@thistlm-\wd0\relax}{#1\ \algorithmicdo\strut}%
}
\makeatother

\acrodef{ASM}{advanced sleep mode}
\acrodef{PAM}{power amplifier module}
\acrodef{OFDM}{orthogonal frequency-division multiplexing}
\acrodef{LoS}{line-of-sight}
\acrodef{NLoS}{non-line-of-sight}
\acrodef{AWGN}{additive white Gaussian noise}
\acrodef{SINR}{signal-to-interference-plus-noise ratio }
\acrodef{PPO}{proximal policy optimization}
\acrodef{EDF}{earliest deadline first}
\acrodef{MARL}{multi-agent reinforcement learning}
\acrodef{DDPG}{deep deterministic policy gradient}
\acrodef{DRL}{deep reinforcement learning}
\acrodef{LLM}{large language model}
\acrodef{SLM}{small language model}
\acrodef{O-RAN}{open radio access network}
\acrodef{RAN}{radio access network}
\acrodef{vRAN}{virtual radio access network}
\acrodef{RIC}{\ac{RAN} intelligent controller}
\acrodef{LLM-hRIC}{LLM empowered hierarchical RIC}
\acrodef{RU}{radio unit}
\acrodef{CU}{central unit}
\acrodef{DU}{distributed unit}
\acrodef{near-RT}{near-real-time}
\acrodef{near-RT RIC}{near-real-time RAN intelligent controller}
\acrodef{non-RT RIC}{non-real-time RAN intelligent controller}
\acrodef{RT RIC}{real-time RAN intelligent controller}
\acrodef{non-RT}{non-real-time}
\acrodef{CNN}{conventional neural network}
\acrodef{IAB}{integrated access and backhaul}
\acrodef{gNB}{next generation node B}
\acrodef{RL}{reinforcement learning}
\acrodef{ML}{machine learning}
\acrodef{vgNB}{virtualized next-generation Node B}
\acrodef{MCS}{modulation and coding scheme}
\acrodef{MU}{mobile user}
\acrodef{GOPS}{giga operation per second}
\acrodef{RB}{resource block}
\acrodef{HW}{hardware}
\acrodef{eMBB}{enhanced Mobile BroadBand}
\acrodef{mMTC}{massive Machine Type Communications}
\acrodef{URLLC}{Ultra-Reliable Low Latency Communications}
\acrodef{eFPGA}{embedded Field-Programmable Gate Array}
\acrodef{RSS}{received signal strength}
\acrodef{USR}{user satisfaction ratio}
\acrodef{MT-JAS}{multi-timescale joint \ac{ASM} and network slicing}
\acrodef{PA}{power amplifier}
\acrodef{FSM}{finite state machine}
\acrodef{MDP}{markov decision process}
\acrodef{IAT}{inter-arrival time}
\acrodef{RSR}{requirement satisfaction ratio}
\acrodef{RSRP}{reference signal received power}
\acrodef{BB}{baseband unit}
\acrodef{RF}{radio frequency}
\acrodef{GAE}{generalized advantage estimation}
\acrodef{MSE}{mean-square-error}
\acrodef{MLP}{multilayer perceptron}
\acrodef{MAC}{medium access control}
\acrodef{OAI}{OpenAirInterface}
\acrodef{HOL}{head-of-line}
\acrodef{TDD}{time-division duplex}
\acrodef{PRB}{physical resource block}
\acrodef{MIMO}{multiple-input multiple-output}
\acrodef{SSB}{synchronization signal block}
\acrodef{SIB1}{system information block type 1}
\acrodef{PDSCH}{physical downlink shared channel}
\acrodef{CDF}{cumulative distribution function}
\acrodef{TD}{temporal difference}
\acrodef{GOPS}{giga operations per second}
\acrodef{KPM}{key performance measurement}
\acrodef{SCS}{subcarrier spacing}
\acrodef{HARQ}{hybrid automatic repeat request}

\begin{document}

\newcommand{\paperTitle}{
\blue{Multi-Timescale RAN Intelligent Control: 
Coordinating Network Slicing and Radio Unit Advanced Sleep Modes for Green O-RAN
}}




\title{\paperTitle}

%
%
\author{Lingyan Bao,~\IEEEmembership{Graduate Student Member,~IEEE}, Seong-Lyun Kim,~\IEEEmembership{Senior Member,~IEEE}, 

Riku Jäntti,~\IEEEmembership{Senior Member,~IEEE}, and Jemin Lee,~\IEEEmembership{Senior Member,~IEEE}
\thanks{
	Jemin Lee (corresponding author), Seong-Lyun Kim, and Lingyan Bao are with the School of Electrical and Electronic Engineering, Yonsei University, South Korea (e-mail: jemin.lee@yonsei.ac.kr;  slkim@ramo.yonsei.ac.kr; lingyan@yonsei.ac.kr).
    
    Jäntti Riku are with the Department of Information and Communications Engineering, Aalto University, Espoo, 02150, Finland. (email: riku.jantti@aalto.fi)
}
}
\maketitle 

\setcounter{page}{1}
\renewcommand\IEEEkeywordsname{Index Terms}

\begin{abstract}
Next-generation \ac{O-RAN} systems must improve energy efficiency while satisfying the heterogeneous \ac{QoS} requirements of coexisting network slices. In this paper, we formulate a constrained optimization problem that jointly captures slice-aware radio resource scheduling, \ac{ASM} decisions, and heterogeneous latency-sensitive traffic, aiming to maximize network-wide energy savings subject to slice-level \ac{RSR} constraints. To solve this tightly coupled problem, we propose the \ac{MT-JAS} framework for multi-cell \ac{O-RAN} systems. Specifically, a transformer-based multi-head \ac{DRL} agent operates at the larger timescale and determines inter-slice radio resource partitioning and target \ac{ASM} depth of each \ac{RU}. At the smaller time scale, a buffer-aware \ac{FSM} and an \ac{EDF} scheduler translate these decisions into fine-grained sleep transitions and packet-level resource scheduling. Simulation results show that \ac{MT-JAS} achieves a better trade-off between energy consumption and slice-level \ac{QoS} satisfaction than decoupled baselines, with the advantage becoming more pronounced under heavier traffic loads. Furthermore, we implement \ac{MT-JAS} on an \ac{OAI}/FlexRIC-based emulation platform with \ac{MAC}-layer \ac{ASM} emulation, demonstrating its practical feasibility with millisecond-level decision latency in a single-cell scenario.
\end{abstract}

    
\acresetall

\section{Introduction}
\label{sec:introduction}

The increasing demand for mobile data and emerging wireless applications has led to growing energy consumption in fifth-generation (5G) and beyond networks \cite{han2020energy}. This trend increases the operational expenditure of mobile network operators and raises concerns regarding the environmental impact of wireless infrastructure \cite{GSMA2025Mobile,li2023carbon}. Consequently, improving network energy efficiency while maintaining service performance has become an important research challenge.

Existing energy-saving approaches commonly exploit long-term traffic variations by deactivating entire cells or sectors during nighttime \cite{you2025greenran} or prolonged low-load periods \cite{alalwani2025ml}. However, such coarse-grained strategies cannot fully exploit short idle intervals arising from bursty packet transmissions. Measurements have shown that \ac{BS} transmissions exhibit intermittent activity even during peak traffic hours, creating numerous \emph{millisecond-level idle intervals} \cite{perez2023characterizing,parzysz2018drastic}. These observations motivate fine-grained energy management that exploits short transmission gaps while accounting for hardware transition delays and service requirements.

Such fine-grained energy management is particularly relevant to the emerging \ac{O-RAN} architecture, which separates \ac{RAN} functions into the \ac{CU}, \ac{DU}, and \ac{RU} to enable flexible deployment and management through open interfaces~\cite{polese2023understanding}. 
Among these components, the \ac{RU} contributes substantially to network power consumption due to its radio-frequency processing and transmission functions \cite{gsm2022mobile}. 
Specifically, the energy footprint of a modern 5G \ac{RU} is predominantly driven by the power required to maintain hardware components (e.g., \acp{PAM}, \acp{BB}, and \ac{RF} chains) in an active state, even during brief idle periods when no data is transmitted. To reduce unnecessary power consumption during short idle intervals, \acp{ASM} allow selected hardware components to be deactivated at different sleep depths \cite{lozano2025kairos}. Deeper sleep modes provide greater energy-saving opportunities but incur longer transition delays, introducing a fundamental trade-off between energy consumption and service latency.

This trade-off becomes more challenging when the \ac{RU} serves multiple network slices. 
Network slicing enables heterogeneous services to share the same physical infrastructure while maintaining distinct \ac{QoS} requirements~\cite{donatti2025energy}. For example, \ac{eMBB} services require substantial radio resources, whereas \ac{URLLC} services impose stringent latency and reliability requirements. Consequently, an aggressive sleep policy may violate the latency requirements of delay-sensitive slices due to wake-up delays, while a conservative one forfeits energy-saving opportunities. Moreover, the inter-slice radio resource allocation determines packet service times and buffer occupancy, which in turn shape the idle intervals available for \ac{ASM}. Since slicing decisions affect the sleep opportunities while sleep decisions affect the transmission opportunities of each slice, \ac{ASM} and network slicing should be jointly optimized. Notably, these two decisions evolve at different timescales: slice resource provisioning should track traffic variations over relatively long control intervals, whereas sleep transitions and packet scheduling must respond to instantaneous buffer and deadline variations at the slot level.

The disaggregated \ac{O-RAN} architecture provides a natural foundation for such multi-timescale control~\cite{polese2023understanding}. Specifically, long-term policy optimization and orchestration are performed at the \ac{non-RT RIC} over timescales larger than 1~s, while the \ac{near-RT RIC} hosts xApps for radio resource control within 10~ms to 1~s~\cite{bao2026evoric,bao2026llm}. More time-critical operations can be executed locally at the \ac{DU} or \ac{RU}, e.g., through real-time control functions or dApps (i.e., lightweight applications co-located with the \ac{DU}) \cite{lacava2025dapps}. This hierarchy makes it possible to place learning-based slice provisioning at the \ac{near-RT RIC} while delegating slot-level sleep execution and scheduling to the \ac{DU}.

Several studies have investigated energy-efficient radio resource scheduling and sleep management. Conventional network slicing approaches mainly focus on resource allocation and load balancing while assuming continuously active BSs \cite{qiao2025resource}. Other studies optimize sleep-mode decisions at relatively coarse timescales without jointly considering slice-aware resource scheduling \cite{masoudi2022digital,razzac2023advanced}. Recently, Kairos \cite{lozano2025kairos} proposed a joint radio resource scheduling and \ac{ASM} control mechanism that consolidates transmissions and selects a feasible sleep depth according to the resulting idle interval. Although Kairos considers heterogeneous service requirements, its formulation focuses on a single cell and does not adapt intra-slice resource for multiple \acp{MU}. EExApp \cite{LuEExAppGR} further investigates the joint optimization of \ac{RU} sleep management and \ac{PRB} scheduling by using \ac{DRL}. However, its sleep action determines the position and duration of sleep slots rather than selecting among multiple sleep depths, and its formulation is limited to a single-\ac{RU} setting.
In summary, existing works still face the following challenges: 1) sleep-depth selection and slice-aware resource scheduling are rarely optimized jointly; 2) coarse-grained slice provisioning is not explicitly coupled with packet-level, deadline-aware scheduling at a smaller timescale; and 3) multi-cell settings, in which the sleep decisions of neighboring \acp{RU} interact through co-channel interference, remain insufficiently addressed.

Motivated by these challenges, we investigate the joint control of \ac{ASM} and radio resource scheduling in multi-cell \ac{O-RAN} systems with network slicing. The resulting problem involves mixed-integer decisions over sleep states and \ac{PRB} allocation, as well as temporal coupling through packet queues and hardware transition delays, which makes it intractable for conventional optimization methods in real time. To address this challenge, we propose the \ac{MT-JAS} framework, which decomposes the joint control according to the \ac{O-RAN} timescale hierarchy. At the larger timescale, a \ac{DRL} agent at the \ac{near-RT RIC} determines the inter-slice resource allocation and target \ac{ASM} depth of each \ac{RU}, whereas at the smaller timescale, local executors at the \acp{DU} translate these decisions into slot-level sleep transitions and packet scheduling. The main contributions of this paper are summarized as follows:

\begin{itemize}

\item We formulate a joint optimization problem for multi-cell \ac{O-RAN} systems that incorporates \ac{ASM} management, slice-aware radio resource scheduling, and heterogeneous latency requirements. To quantify slice-level service quality, we define the \ac{RSR} as the key performance metric and maximize the network-wide energy savings subject to slice-specific \ac{RSR} constraints. 

\item We develop the \ac{MT-JAS} framework, which coordinates learning-based resource provisioning with lightweight local execution across two timescales. At the larger timescale, the xApp in the \ac{near-RT RIC} determines the slice \ac{PRB} ratios and target \ac{ASM} depth of each \ac{RU}. At the smaller timescale, a buffer-aware \ac{FSM} and a slicing-constrained \ac{EDF} scheduler at each \ac{DU} execute symbol-level sleep transitions and deadline-aware \ac{PRB} scheduling.

\item We design a parameter-shared, transformer-based multi-head \ac{PPO} agent for the larger-timescale decisions. The transformer encoder exploits historical traffic observations and lightweight neighboring-load indicators to mitigate partial observability, while separate actor heads handle the hybrid continuous--discrete action space. Furthermore, Lagrangian multipliers are adaptively updated using slice-level \ac{RSR} violations aggregated across \acp{RU}, guiding the energy--\ac{QoS} trade-off without introducing a combinatorial network-wide action space.

\item We evaluate \ac{MT-JAS} through multi-cell system-level simulations and an \ac{OAI}/FlexRIC-based single-cell emulation platform. Simulation results show that \ac{MT-JAS} achieves the highest objective value in most of the considered settings, with the advantage becoming more pronounced as traffic load and user density increase. The emulation realizes the proposed control loop within an executable 5G protocol stack using \ac{MAC}-layer \ac{PDSCH} suppression and slicing-constrained scheduling, and demonstrates millisecond-level decision latency.

\end{itemize}

The remainder of this paper is organized as follows. Section~\ref{sec:Network} presents the system model and problem formulation. Section~\ref{sec:proposed_framework} introduces the proposed MT-JAS framework. Section~\ref{sec:simulation} presents the simulation setup, performance evaluation, and \ac{OAI}/FlexRIC-based emulation results. Finally, Section~\ref{sec:conclusion} concludes the paper.

\acresetall
\section{System Model} \label{sec:Network}
In this section, we first describe the considered multi-cell \ac{O-RAN} system with integrated \ac{ASM} management and network slicing, followed by the downlink transmission model and the \ac{RU} energy consumption model. Then, we define the \ac{RSR} as the key performance metric for slice-level service quality and formulate the joint \ac{ASM} and slicing optimization problem.

\subsection{Network Description}
\begin{figure}[t]
    \centering
    \includegraphics[width=0.5\textwidth]{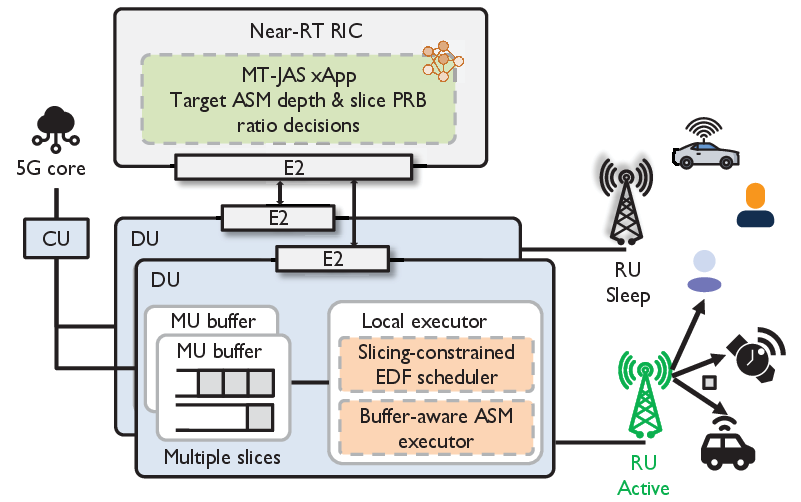}
    \caption{The proposed multi-cell \ac{O-RAN} system that jointly supports network slicing and \ac{ASM} control}
    \label{fig:system_model}
\end{figure}

We consider a multi-cell \ac{O-RAN} system that supports \ac{ASM} management and network slicing for downlink transmission, as illustrated in Fig.~\ref{fig:system_model}. Let $R$ denote the number of \acp{RU} and $\mathcal{U} = \{1, \dots, U\}$ the set of \acp{MU}, with \acp{RU} indexed by $r \in \{1,\cdots,R\}$. Each \ac{RU} is connected to a single \ac{DU} and supports a set of network slices, denoted by $\mathcal{J} = \{1, \dots, J\}$, with heterogeneous traffic characteristics and \ac{QoS} requirements. 
Each \ac{MU} subscribes to one network slice and associates with the \ac{RU} providing the highest \ac{RSRP} \cite{lu2024multi}.

As illustrated in Fig.~\ref{fig:system_model}, a centralized \ac{near-RT RIC} is connected to multiple \acp{DU} through the E2 interface. The joint control is performed at two timescales. At the larger timescale, i.e., once per control interval, an xApp at the \ac{near-RT RIC} determines the target \ac{ASM} depth and inter-slice radio resource allocation of each \ac{RU}. At the smaller timescale, i.e., in each scheduling slot, a local executor at each \ac{DU} performs the corresponding sleep transitions and \ac{PRB} scheduling. The detailed design of both timescales is presented in Section~\ref{sec:proposed_framework}.

\subsection{Transmission Model}
We consider a downlink single-antenna system in which each \ac{RU} transmits packets to its associated \acp{MU}. 
The system bandwidth is divided into $M$ \acp{PRB}.
Let $t$ denote a scheduling slot and $n \in \mathcal{N}_t$ denote an \ac{OFDM} symbol within the $t$-th slot. 
Assuming that scheduling decisions are determined on a per-\ac{PRB} basis, the \ac{SINR} experienced by the $u$-th \ac{MU} associated with the $r$-th \ac{RU} on the $m$-th \ac{PRB} during the $n$-th symbol of the $t$-th time slot is formulated as
\begin{equation} \label{SINR}
    \gamma_{u,r,m,t}[n] = \frac{P_{\mathrm{PRB}} |h_{u,r,m,t}[n]|^2}{I_{u,r,m,t}^{\mathrm{inter}}[n] + N_0 B_{\mathrm{PRB}}},
\end{equation}
where $P_{\mathrm{PRB}}$ is the transmission power of per \ac{PRB}, $h_{u,r,m,t}[n]$ represents the corresponding channel response, $N_0$ is the noise power spectral density, and $B_{\mathrm{PRB}}$ is the \ac{PRB} bandwidth. Furthermore, in \eqref{SINR}, $I_{u,r,m,t}^{\mathrm{inter}}[n]$ is the aggregate inter-cell interference caused by universal frequency reuse among neighboring \acp{RU}.
\rblue{Similar to~\cite{oh2013dynamic,wang2024base}, we adopt a fully loaded interference model, i.e., each non-sleeping \ac{RU} is assumed to transmit on all \acp{PRB}.}\footnote{\rblue{This assumption yields a conservative estimate of the achievable \ac{RSR}. }}

To characterize the resource allocation, we introduce a binary decision variable $x_{u,r,m,t}[n] \in \{0,1\}$, which equals $1$ if the $m$-th \ac{PRB} during the $n$-th symbol of the $t$-th slot is allocated to the $u$-th \ac{MU} connected to the $r$-th \ac{RU}, and $0$ otherwise. 
To prevent intra-cell interference, each \ac{PRB} is allocated exclusively to at most one \ac{MU}. The exclusivity constraint is given by
\begin{equation} \label{eq:RB_constraint}
    \sum_{u \in \mathcal{U}_r} x_{u,r,m,t}[n] \leq 1, \quad \forall m,r, t, n \in \mathcal{N}_t,
\end{equation}
where $\mathcal{U}_r$ denotes the subset of \acp{MU} associated with the $r$-th \ac{RU}.
In the context of network slicing, strict logical isolation is imposed. The total number of \acp{PRB} allocated to the $j$-th slice in the $t$-th slot at the $r$-th \ac{RU} is upper-bounded by $X_{r,j,k}^{\max}$, which can be expressed as
\begin{equation}
    \sum_{m=1}^{M} \sum_{u \in \mathcal{U}_{r,j}} x_{u,r,m,t}[n] \leq X_{r,j,k}^{\max}, \forall r,t,j,n \in \mathcal{N}_t,
\end{equation}  
where $\mathcal{U}_{r,j}$ denotes the subset of \acp{MU} associated with the $r$-th \ac{RU} and subscribing to the $j$-th slice.

\subsection{\texorpdfstring{\ac{RU} Energy Consumption Model}{RU Energy Consumption Model}} \label{subsec:energy}
Let $s \in \mathcal{S}_{\mathrm{ASM}} = \{0, 1, 2, 3\}$ denote an available \ac{ASM} state, corresponding to idle ($s=0$), ASM 1 ($s=1$), ASM 2 ($s=2$), and ASM 3 ($s=3$), respectively.
Their normalized power consumption and transition latency are summarized in Table \ref{tab:ASM} \cite{lozano2025kairos,renga2023trading,salem2019traffic}.
\begin{table}[t]
    \centering
    \caption{\ac{ASM} Characteristics}
    \label{tab:ASM}
    \renewcommand{\arraystretch}{1.2}
    \begin{tabular}{c|c|c|c}
        \hline
        \textbf{Mode} & \textbf{Deactivated HW} & \textbf{\begin{tabular}[c]{@{}c@{}}Normalized Power \\ Consumption ($\kappa_s$) \end{tabular}} & \textbf{\begin{tabular}[c]{@{}c@{}}Transition \\ Time ($\mu$s) ($\delta_s^{\text{switch}}$) \end{tabular}}\\ \hline
        Idle & - & 1.00 & 0 \\ \hline
        ASM 1 & PAM & 0.67 & 37 \\ \hline
        ASM 2 & PAM, BB & 0.55 & 500 \\ \hline
        ASM 3 & PAM, BB, RF & 0.23 & 5000 \\ \hline
    \end{tabular}
\end{table}
To account for hardware transitions, we define the extended state set \rblue{$\mathcal{S}=\mathcal{S}_{\mathrm{ASM}}\cup\{\mathrm{tr}_s : s \in \mathcal{S}_{\mathrm{sl}}\}$, where $\mathrm{tr}_s$ denotes the hardware transition between the idle state and the state $s \in \mathcal{S}_\mathrm{sl}$ in either direction, where $\mathcal{S}_{\mathrm{sl}} = \mathcal{S}_{\mathrm{ASM}}\setminus\{0\}$ is the set of sleep depths.}\footnote{During a hardware transition, the payload transmission is unavailable.}
Let $z_{r,t,s}[n]\in\{0,1\}, \forall s\in\mathcal{S}$ indicate whether the $r$-th \ac{RU} is in state $s$ during the $n$-th symbol of the $t$-th slot.  
The transition latency associated with \ac{ASM} depth $s$ is denoted by $\delta_s^{\mathrm{switch}}$. 
To capture the energy-saving gains derived from \ac{ASM} management, we normalize the RU energy footprint of states by that in the idle state, denoted by $\kappa_s$. In the absence of hardware-specific transition power measurements, we assume \rblue{$\kappa_{\mathrm{tr}_s}=1, \forall s \in \mathcal{S}_{\mathrm{sl}}$}. \rblue{Moreover, the power consumption of the idle state is considered without that of data transmission~\cite{lozano2025kairos}, and $\kappa_0=1$ is applied to the idle state regardless of the number of allocated \acp{PRB}.\footnote{\rblue{This is motivated by recent measurements showing that a substantial part of the \ac{RU} power consumption is static, i.e., less dependent on the traffic load~\cite{altahmeesschi2025enhancing}.
}}}
Finally, the normalized energy consumption of the $r$-th \ac{RU} at the $t$-th slot, accounting for both the settled states and the transition periods, is formulated as
\begin{equation} \label{eq:slot_energy}
    \hat{E}_{r}[t] = \sum_{n \in \mathcal{N}_t}  \sum_{s \in \mathcal{S}} z_{r,t,s}[n] \kappa_s.
\end{equation}
Consequently, the accumulated normalized energy consumption of the $r$-th \ac{RU} over an observation window of $K$ control intervals is given by
\begin{equation} \label{eq:total_energy}
    E_r = \sum_{k=1}^K \sum_{t \in \mathcal{T}_k} \hat{E}_{r}[t],
\end{equation}
where $\mathcal{T}_k$ denotes the set of slots within the $k$-th control interval.
We adopt a downlink-only abstraction without modeling uplink reception.\footnote{
This abstraction allows us to focus on the energy-latency trade-off induced by downlink scheduling and sleep-mode selection.}

\subsection{\red{Requirement Satisfaction Ratio of Slice}}
Let $d_{u,j,q}$ denote the actual transmission latency experienced by the $q$-th packet of the $u$-th \ac{MU}.
The satisfaction indicator is defined as
\begin{equation}
    \mathbbm{1}_{u,j,q} = \begin{cases} 
    1, & \text{if } d_{u,j,q} \le D_{j}^{\max}, \\
    0, & \text{otherwise},
    \end{cases}
\end{equation}
where $D_{j}^{\max}$ denote the maximum tolerable packet latency of the $j$-th slice. 
Let $\mathcal{Q}_u$ denote the set of packets generated by the $u$-th \ac{MU} during the observation window of the $K$-th control intervals.
The \ac{RSR} $\mathcal{R}_{u,j}$ of the $u$-th \ac{MU} in the $j$-th slice is defined as
\begin{equation}\label{eq:SR_UE}
    \mathcal{R}_{u,j} = \frac{\sum_{q \in \mathcal{Q}_{u}} \mathbbm{1}_{u,j,q}}{|\mathcal{Q}_{u}|}.
\end{equation}

Finally, using \eqref{eq:SR_UE}, the \ac{RSR} of the $j$-th slice at the $r$-th \ac{RU} is defined as the average \ac{RSR} of its associated \acp{MU}, given by
\begin{equation} \label{eq:mu_rsr}
    \mathcal{R}_{r,j} = \frac{\sum_{u \in \mathcal{U}_{r,j}}\mathcal{R}_{u,j}}{| \mathcal{U}_{r,j}|} ,
\end{equation}
where $\mathcal{U}_{r,j}$ denotes the set of the \acp{MU} associated with the $r$-th \ac{RU} and subscribing to the $j$-th slice.

\subsection{Problem Formulation}
In this paper, we aim to investigate the fundamental trade-off between the slice \ac{RSR} and \ac{RU} energy consumption by jointly optimizing the fine-grained \ac{PRB} scheduling and the \ac{ASM} configurations over $K$ control intervals. Let $\omega_j$ and $\omega_0$ denote the weights assigned to the \ac{RSR} of the $j$-th slice and the energy-saving objective, respectively. The joint optimization problem is formulated as
\begin{subequations}\label{eq:primal_problem}
    \begin{align}
        \mathcal{P}: ~\max_{\mathbf{X}, \mathbf{Z}} & \sum_{r=1}^{R}\left( \sum_{j \in \mathcal{J}} \omega_j \mathcal{R}_{r,j} + \omega_0 \left( 1 - \frac{E_{r}}{E_{r}^{\max}} \right) \right) \label{eq:obj_func}\\
        \mathrm{s.t.}
            ~& \sum_{u \in \mathcal{U}_r} x_{u,r,m,t}[n] \leq z_{r,t,0}[n],  \forall r, m, t, n \in \mathcal{N}_t, \label{eq:c_coupling} \\
            ~& \sum_{m=1}^{M} \sum_{u \in \mathcal{U}_{r,j}} x_{u,r,m,t}[n] \leq X_{r,j,k}^{\max}, \quad \forall r, j, t, n \in \mathcal{N}_t, \label{eq:c_slice_cap} \\
            ~& \sum_{s \in \mathcal{S}} z_{r,t,s}[n] = 1, \quad \forall r, t, n \in \mathcal{N}_t, \label{eq:c_asm_unique} \\
            ~& \mathcal{R}_{r,j} \geq \bar{\theta}_j, \quad \forall r, j, \label{eq:QoS} \\
            ~& x_{u,r,m,t}[n] \in \{0,1\}, \quad \forall u, r, m, t, n \in \mathcal{N}_t, \label{eq:c_binary_x} \\
            ~& z_{r,t,s}[n] \in \{0,1\}, \quad \forall r, t, s, n \in \mathcal{N}_t, \label{eq:c_binary_z} \\
            ~& \rblue{z_{r,t,s'}[n] \leq \sum_{s \in \mathcal{P}(s')} z_{r,t,s}[n-1], ~\forall r,t,n,s' \in \mathcal{S},} \label{eq:c_trans_path} \\
            ~& \rblue{\sum_{\ell=0}^{L_s-1} z_{r,t,\mathrm{tr}_s}[n+\ell] + z_{r,t,s}[n+L_s]} \nonumber \\
            ~& \rblue{\quad \geq (L_s+1)\big(z_{r,t,0}[n-1] + z_{r,t,\mathrm{tr}_s}[n] - 1\big),} \nonumber \\
            ~& \rblue{\qquad \forall r,t,n,s \in \mathcal{S}_{\mathrm{sl}},} \label{eq:c_trans_sleep} \\
            ~& \rblue{\sum_{\ell=0}^{L_s-1} z_{r,t,\mathrm{tr}_s}[n+\ell] + z_{r,t,0}[n+L_s]} \nonumber \\
            ~& \rblue{\quad \geq (L_s+1)\big(z_{r,t,s}[n-1] + z_{r,t,\mathrm{tr}_s}[n] - 1\big),} \nonumber \\
            ~& \rblue{\qquad \forall r,t,n,s \in \mathcal{S}_{\mathrm{sl}},} \label{eq:c_trans_wake}
    \end{align}
\end{subequations}
where $\mathcal{R}_{r,j}$ and $E_r$ are in \eqref{eq:mu_rsr} and \eqref{eq:total_energy}, respectively, and $\mathbf{X} \triangleq \{x_{u,r,m,t}[n]\}$ and $\mathbf{Z} \triangleq \{z_{r,t,s}[n]\}$ denote the sets of \ac{PRB} scheduling and \ac{RU} operating-state variables, respectively.
\rblue{To capture the hardware transition dynamics, let $L_s = \lceil \delta_s^{\mathrm{switch}} / T_{\mathrm{sym}} \rceil$ denote the number of \ac{OFDM} symbols occupied by the transition time, $\delta_s^{\mathrm{switch}}$ durations $T_{\mathrm{sym}}$. Moreover, $\mathcal{P}(s')$ denotes the set of admissible predecessor states of state $s'$, given by $\mathcal{P}(0) = \{0\} \cup \{\mathrm{tr}_s : s \in \mathcal{S}_{\mathrm{sl}}\}$, $\mathcal{P}(s) = \{s, \mathrm{tr}_s\}$, and $\mathcal{P}(\mathrm{tr}_s) = \{\mathrm{tr}_s, 0, s\}$, $\forall s \in \mathcal{S}_{\mathrm{sl}}$. With a slight abuse of notation, the symbol indices $n-\ell$ and $n+\ell$ run across slot boundaries, i.e., the first symbol preceding in slot $t$ is the last symbol of slot $t-1$.} In the objective function, $E_{r}^{\max}$ represents the energy consumption that the $r$-th \ac{RU} remains fully in the idle state throughout the entire observation window. 
Here, $1 - E_r/E_r^{\max} \in [0,1]$ denotes the normalized energy-saving ratio of the $r$-th \ac{RU}, which has the same range as the \ac{RSR} metric and thus allows the two terms in~\eqref{eq:obj_func} to be combined on a comparable scale.
Furthermore, constraint \eqref{eq:c_coupling} permits \ac{PRB} scheduling only when the RU is in the idle state, i.e., $z_{r,t,0}[n]=1$. Constraint \eqref{eq:c_slice_cap} strictly enforces the logical isolation among network slices by capping the instantaneous \ac{PRB} resources provisioned to each slice. Constraint \eqref{eq:c_asm_unique} restricts the \ac{RU} to operate in exactly one \ac{ASM} hardware state at any given instant. Constraint \eqref{eq:QoS} \rblue{specifies} the minimum \ac{RSR} requirement $\bar{\theta}_j$ of heterogeneous slice services, while \eqref{eq:c_binary_x} and \eqref{eq:c_binary_z} specify the binary nature of the decision variables. \rblue{Note that \eqref{eq:QoS} can be infeasible under heavy loads, and is handled through Lagrangian relaxation in Section~\ref{sec:proposed_framework}, whose adaptive multipliers its violations rather than strictly enforcing it.}
\rblue{Furthermore, the constraints \eqref{eq:c_trans_path}--\eqref{eq:c_trans_wake} characterize the transition latency of the \ac{RU} hardware. Specifically, the constraint \eqref{eq:c_trans_path} ensures that the \ac{RU} can only switch between the idle state and depth $s$ through the corresponding transition state $\mathrm{tr}_s$
In the constraint \eqref{eq:c_trans_sleep}, the term $z_{r,t,0}[n-1] + z_{r,t,\mathrm{tr}_s}[n] - 1$ equals to one if the \ac{RU} initiates a deactivation toward depth $s$ at the $n$-th symbol, and is non-positive otherwise. Therefore, constraint \eqref{eq:c_trans_sleep} enforces that, once a deactivation is initiated, the \ac{RU} remains in $\mathrm{tr}_s$ for $L_s$ consecutive symbols and then settles in depth $s$. Similarly, in constraint \eqref{eq:c_trans_wake}, the term $z_{r,t,s}[n-1] + z_{r,t,\mathrm{tr}_s}[n] - 1$ indicates the initiation of a wake-up from depth $s$, and the \ac{RU} is enforced to remain in $\mathrm{tr}_s$ for $L_s$ consecutive symbols before returning to the idle state. Together with \eqref{eq:c_coupling}, these constraints imply that no payload can be transmitted from the initiation of a wake-up until the \ac{RU} is returned to the idle state. }

Note that problem $\mathcal{P}$ involves a large-scale mixed-integer optimization over tightly coupled \ac{RU} states and \ac{PRB} scheduling decisions. Moreover, the latency-based \ac{RSR} depends on packet arrivals, queue evolution, and hardware transition delays, introducing temporal coupling across consecutive scheduling intervals. Directly solving such a high-dimensional problem online is therefore computationally prohibitive for real-time network control.

To address this challenge, we develop a multi-timescale control framework, i.e., \ac{MT-JAS}, decomposing the decision process according to the timescales of resource provisioning and packet-level execution.
This decomposition substantially reduces the dimensionality of the learning-based decision space while preserving responsiveness to short-term traffic and queue variations. Details of the proposed framework are provided in Section \ref{sec:proposed_framework}.

\section{Multi-timescale Joint \ac{ASM} and Network Slicing Framework} \label{sec:proposed_framework} 
\begin{figure*}[h]
    \centering
    \includegraphics[width=0.9\textwidth]{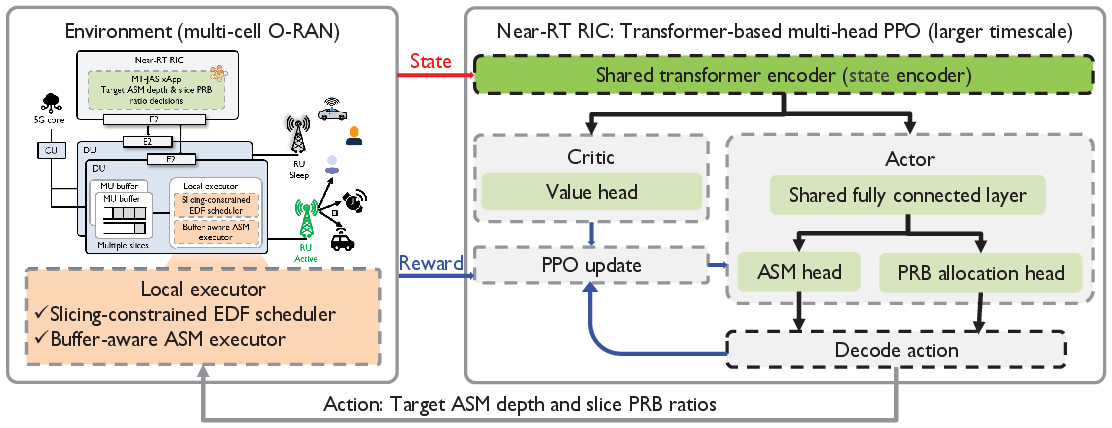}
    \caption{Architecture of the proposed MT-JAS framework, in which the near-RT RIC determines the target ASM depth and slice PRB ratios at the larger timescale, and the local executor at each DU performs ASM control and EDF scheduling at the smaller timescale.}
    \label{fig:Algorithm}
\end{figure*}

In this section, we present the \ac{MT-JAS} framework to solve problem \eqref{eq:primal_problem} through two coordinated decision layers: a larger-timescale control layer at the \ac{near-RT RIC} and a smaller-timescale execution layer at the \acp{DU}, as illustrated in Fig.~\ref{fig:Algorithm}. The details are provided as follows:
\begin{itemize}
    \item \textbf{Larger timescale control (at Near-RT RIC):} 
    At each control interval,  
    a transformer-based multi-head \ac{PPO} agent jointly determines the target \ac{ASM} depth and the inter-slice \ac{PRB} allocation of each \ac{RU} based on its local observation and historical network states.
    \item \textbf{Smaller timescale execution (at \ac{DU}):} 
    At each scheduling slot, the local executor translates the larger-timescale decisions into fine-grained \ac{ASM} transitions and \ac{PRB} scheduling according to the current queue and channel states. Specifically, a buffer-aware \ac{ASM} executor determines the operating states of the \ac{RU}, while a slicing-constrained \ac{EDF} scheduler allocates \acp{PRB} to each \ac{MU} subject to the per-symbol slice-specific \ac{PRB} quotas, determined by the \ac{near-RT RIC}.
\end{itemize}
By decoupling computationally intensive \ac{DRL} inference from fine-grained \ac{MAC} operations, the proposed design reduces the online computational burden while retaining responsiveness to short-term traffic variation. The following subsections 
1) formulate the larger-timescale decision process as a \ac{MDP}, 2) present the transformer-based multi-head \ac{PPO} agent and its training procedure, 3) describe the smaller-timescale \ac{ASM} execution and slicing-constrained \ac{PRB} scheduling, and 4) analyze the computational complexity of the proposed framework.

\subsection{\texorpdfstring{Larger-Timescale \ac{MDP}}{Larger-Timescale MDP}}
At the larger control timescale, the transformer-based multi-head \ac{PPO} agent is deployed as an xApp in the \ac{near-RT RIC}. The xApp observes the network state and determines the slice-specific \ac{PRB} allocation and target \ac{ASM} depth for each \ac{RU}. 
A parameter-shared policy is employed across \acp{RU}, while an individual action is generated for each \ac{RU} based on its corresponding observation. Let $a_{r,k}\in\mathcal{S}_{\mathrm{ASM}}$ denote the target \ac{ASM} depth selected for the $r$-th RU during the $k$-th control interval. 
Accordingly, the larger-timescale control process is formulated as a \ac{MDP}.

\subsubsection{\texorpdfstring{State Space}{State Space}}
The PPO agent observes two categories of features: 1) the \textit{intra-cell traffic and latency features} (e.g., queue lengths, achievable rates, and remaining packet deadlines), which characterize the local service demand and urgency; and 2) the \textit{potential inbound \acp{MU} from neighboring \acp{RU}}, which indicate the traffic that may shift to the \ac{RU} under changing channel conditions.
\red{The potential-inbound-\ac{MU} feature allows each RU to account for potential \ac{MU} arrivals from neighboring cells without requiring explicit inter-RU information exchange. This enables the shared policy to adapt its decisions based on locally available information.}
Furthermore, to mitigate the partial observability inherent in highly dynamic network environments, the agent tracks these features across multiple control intervals. Specifically, the local state $\mathbf{s}_{r,k}$ of the $r$-th \ac{RU} at the $k$-th control interval is constructed by temporally structuring these features into historical and current observations, detailed as follows.

\textit{a) Historical observations:} To capture the temporal evolution of network traffic, we stack the observations of the $W$ most recent control intervals. Let $\mathbf{o}_{r,k-w}$, $w\in\{1,\ldots,W\}$, denote the observation of the $r$-th \ac{RU} in the $(k-w)$-th control interval, which consists of the following slice-level features.
\begin{itemize}
    \item \textit{Target \ac{ASM} depth:} $a_{r,k-w} \in \mathcal{S}_{\mathrm{ASM}}$, i.e., the target \ac{ASM} depth selected for the $r$-th \ac{RU} in the $(k-w)$-th control interval.
    \item \textit{Slice \ac{PRB} ratios:} $\boldsymbol{\eta}_{r,k-w} = [\eta_{r,1,k-w},\ldots,\eta_{r,J,k-w}]$.
    \item \textit{Average achievable rates:} $\bar{\boldsymbol{C}}_{r,k-w} = [\bar{C}_{r,1,k-w},\ldots,\bar{C}_{r,J,k-w}]$, where $\bar{C}_{r,j,k-w}$ denotes the average achievable rate of the \acp{MU} associated with the $r$-th \ac{RU} and subscribing to the $j$-th slice.
    \item \textit{Numbers of associated \acp{MU}:} $\boldsymbol{N}^{\mathrm{assoc}}_{r,k-w} = [N^{\mathrm{assoc}}_{r,1,k-w},\ldots,N^{\mathrm{assoc}}_{r,J,k-w}]$, where $N^{\mathrm{assoc}}_{r,j,k-w} = |\mathcal{U}^{\mathrm{assoc}}_{r,j,k-w}|$ and $\mathcal{U}^{\mathrm{assoc}}_{r,j,k-w}$ denotes the set of \acp{MU} associated with the $r$-th \ac{RU} and subscribing to the $j$-th slice.
    \item \textit{Average queue lengths:} $\bar{\boldsymbol{Q}}_{r,k-w} = [\bar{Q}_{r,1,k-w},\ldots,\bar{Q}_{r,J,k-w}]$, where $\bar{Q}_{r,j,k-w}$ denotes the average buffer queue length of the $j$-th slice.
    \item \textit{Slice \acp{RSR}:} $\boldsymbol{\mathcal{R}}_{r,k-w} = [\mathcal{R}_{r,1,k-w},\ldots,\mathcal{R}_{r,J,k-w}]$, where $\mathcal{R}_{r,j,k-w}$ denotes the \ac{RSR} achieved by the $j$-th slice.
    \item \textit{Numbers of potential inbound \acp{MU}:} $\boldsymbol{N}^{\mathrm{in}}_{r,k-w} = [N^{\mathrm{in}}_{r,1,k-w},\ldots,N^{\mathrm{in}}_{r,J,k-w}]$, where $N^{\mathrm{in}}_{r,j,k-w} = |\mathcal{U}^{\mathrm{in}}_{r,j,k-w}|$, and the set of potential inbound \acp{MU} is defined as
    \begin{equation}
    \label{eq:inbound_users_slice}
    \begin{aligned}
    \mathcal{U}_{r,j,k-w}^{\mathrm{in}}
    = \Bigg\{ & u \in \bigcup_{r'\in\mathcal{V}_r} \mathcal{U}_{r',j,k-w}^{\mathrm{assoc}} \;\Bigg|\; 
    \\ 
    & \quad L_{u,r,k-w} - L_{u,r',k-w} < L^{\mathrm{th}} \Bigg\}.
    \end{aligned}
    \end{equation}
    Here, $L_{u,r,k-w}$ denotes the path loss between the $u$-th \ac{MU} and the $r$-th \ac{RU}, $\mathcal{V}_r$ denotes the set of neighboring \acp{RU} of the $r$-th \ac{RU}, and $L^{\mathrm{th}}$ is the path-loss difference threshold.\footnote{The \ac{PPO} agent does not explicitly trigger or coordinate \ac{MU} handovers. Instead, $\boldsymbol{N}^{\mathrm{in}}_{r,k-w}$ serves as a lightweight proxy for the neighboring traffic pressure, allowing the policy to account for \acp{MU} that may become associated with the $r$-th \ac{RU} under changing channel conditions.}
    \item \textit{Minimum remaining deadlines:} $\boldsymbol{D}^{\min}_{r,k-w} = [D^{\min}_{r,1,k-w},\ldots,D^{\min}_{r,J,k-w}]$, where $D^{\min}_{r,j,k-w}$ denotes the most stringent remaining packet deadline of the $j$-th slice, given by
    \begin{equation}
    \label{eq:min_deadline_slice}
    D^{\min}_{r,j,k-w} = \min_{u \in \mathcal{U}^{\mathrm{assoc}}_{r,j,k-w}} \; \min_{q \in \mathcal{Q}^{\mathrm{b}}_{u,k-w}} \left( D^{\mathrm{req}}_{u,q} - \tau_{k-w} \right).
    \end{equation}
    Here, $\mathcal{Q}^{\mathrm{b}}_{u,k-w}$ denotes the set of backlogged packets of the $u$-th \ac{MU}, $D^{\mathrm{req}}_{u,q}$ denotes the absolute deadline of the $q$-th packet, and $\tau_{k-w}$ denotes the end time of the $(k-w)$-th control interval. If no packet of the $j$-th slice is backlogged, we set $D^{\min}_{r,j,k-w} = D^{\max}_j$.
\end{itemize}
Consequently, the historical observation of the $(k-w)$-th control interval is given by
\begin{equation}
\label{eq:obs_his}
\mathbf{o}_{r,k-w} = \left[
\begin{aligned}
& a_{r,k-w},\ \boldsymbol{\eta}_{r,k-w},\ \bar{\boldsymbol{C}}_{r,k-w},\ \boldsymbol{N}^{\mathrm{assoc}}_{r,k-w}, \\
& \bar{\boldsymbol{Q}}_{r,k-w},\ \boldsymbol{\mathcal{R}}_{r,k-w},\ \boldsymbol{N}^{\mathrm{in}}_{r,k-w},\ \boldsymbol{D}^{\min}_{r,k-w}
\end{aligned}
\right].
\end{equation}


\textit{b) Current observation:} To capture the instantaneous network urgency without inflating the state dimension, the current observation $\mathbf{o}^{\mathrm{cur}}_{r,k}$ includes only the most time-critical features, given by
\begin{equation}
\label{eq:current_obs}
\mathbf{o}^{\mathrm{cur}}_{r,k} = \left[ \boldsymbol{N}^{\mathrm{assoc}}_{r,k}, \bar{\boldsymbol{Q}}_{r,k}, \boldsymbol{N}^{\mathrm{in}}_{r,k}, \boldsymbol{D}^{\min}_{r,k} \right].
\end{equation}

\textit{c) State construction:} To preserve the temporal context while maintaining a Markovian state representation, the state of the $r$-th \ac{RU} is obtained by concatenating the historical and current observations as
\begin{equation}
\label{eq:final_state}
\mathbf{s}_{r,k} = \left[ \mathbf{o}_{r,k-W}, \ldots, \mathbf{o}_{r,k-1}, \mathbf{o}^{\mathrm{cur}}_{r,k} \right].
\end{equation}

\subsubsection{\texorpdfstring{Action space}{Action Space}}
A multi-head \ac{PPO} agent is implemented to generate a joint action for the $r$-th \ac{RU} at the $k$-th control interval. The composite action tuple is defined as $\mathbf{A}_{r,k} = \{ \boldsymbol{\eta}_{r,k}, a_{r,k} \}$, where $\boldsymbol{\eta}_{r,k}$ and $a_{r,k}$ are defined as follows.
\begin{itemize}
    \item \text{\textit{a. Continuous slice provisioning:}} $\boldsymbol{\eta}_{r,k} = [\eta_{r,1,k}, \ldots, \eta_{r,J,k}]$ represents the proportions of \ac{PRB} capacity allocated to heterogeneous slices. These continuous variables are subject to the normalization constraint $\sum_{j=1}^{J} \eta_{r,j,k} = 1$ and $\eta_{r,j,k} \in [0,1], \forall j \in \mathcal{J}$.
    \item \text{\textit{b. Discrete target \ac{ASM} depth:}} $a_{r,k} \in \mathcal{S}_{\mathrm{ASM}} = \{0, 1, 2, 3\}$ denotes the discrete target \ac{ASM} depth that the $r$-th \ac{RU} is allowed during the $k$-th control interval.
\end{itemize}

\subsubsection{\texorpdfstring{Reward function}{Reward Function R}}
The primary objective of the \ac{PPO} agent is to maximize the system utility, formulated in \eqref{eq:obj_func}, while adhering to the slice-level \ac{RSR} constraints in \eqref{eq:QoS}. To align the \ac{PPO} feedback with this mathematical objective, the composite reward $R_{r,k}$ of the $k$-th control interval incorporates an objective reward $R_{r,k}^{\mathrm{Obj}}$, a dense progress reward $R_{r,k}^{\mathrm{Prog}}$, and a dynamic Lagrangian penalty $R_{r,k}^{\mathrm{Pen}}$ as
\begin{equation} \label{eq:reward_composite}
    R_{r,k} = R_{r,k}^{\mathrm{Obj}} + R_{r,k}^{\mathrm{Prog}} - R_{r,k}^{\mathrm{Pen}}.
\end{equation}
The individual reward components are designed as follows.

\text{\textit{a. Objective alignment reward $R_{r,k}^{\mathrm{Obj}}$:}} This term directly maps the target function in \eqref{eq:obj_func} to the reward, capturing the fundamental trade-off between slice satisfaction and energy conservation as
\begin{equation} \label{eq:reward_obj}
    R_{r,k}^{\mathrm{Obj}} = \sum_{j=1}^J \omega_j \mathcal{R}_{r,j,k} + \omega_0 \left( 1 - \frac{E_{r,k}}{E_{r,k}^{\max}} \right),
\end{equation}
where $\mathcal{R}_{r,j,k}$ is the achieved \ac{RSR} during the $k$-th control interval and $E_{r,k}$ is the control interval energy consumption and $E_{r,k}^{\max}$ denotes the baseline energy consumption when $r$-th \ac{RU} remains continuously in the idle state throughout at the $k$-th control interval.
Accordingly, $1-E_{r,k}/E_{r,k}^{\max}$ represents the normalized energy-saving ratio relative to the no-ASM baseline.

\text{\textit{b. Service progress reward $R_{r,k}^{\mathrm{Prog}}$:}} To mitigate the sparse-reward pathology caused by bursty traffic, we construct a dense progress reward\footnote{When packet arrivals are extremely sparse, \ac{RSR} metrics yield high-variance, delayed feedback that destabilizes policy learning. The progress reward effectively acts as a dense guidance signal for empty or nearly empty buffers.} as
\begin{equation} \label{eq:reward_prog}
    R_{r,k}^{\mathrm{Prog}} = \frac{b_{r,k}}{b_{r,k}^{\mathrm{total}} + \epsilon_0},
\end{equation}
where $b_{r,k}$ denotes the number of successfully transmitted bits, $b_{r,k}^{\mathrm{total}}$ is the total number of backlogged bits in the \ac{RU} buffers at the $k$-th control interval, and $\epsilon_0$ is a small positive constant preventing division by zero.

\text{\textit{c. Dynamic constraint penalty $R_{r,k}^{\mathrm{Pen}}$:}} To penalize the violations of the \ac{QoS} constraints in \eqref{eq:QoS}, we employ dynamic Lagrangian multipliers $\lambda_{j}$ to adaptively regularize the reward as
\begin{equation} \label{eq:reward_penalty}
    R_{r,k}^{\mathrm{Pen}} = \sum_{j=1}^J \lambda_{j} \cdot \bar{V}_{r,j,k},
\end{equation}
where $\bar{V}_{r,j,k} = \max\left(0, \bar{\theta}_{j} - \mathcal{R}_{r,j,k}\right)$ quantifies the constraint violation for the $j$-th slice. The multipliers $\lambda_{j}$ are dynamically updated per episode via dual subgradient ascent (as detailed in \eqref{eq:lagrangian_multipliers}) to tighten the penalty whenever constraints are breached.

\subsection{Larger-Timescale \ac{ASM} and Inter-slice Resource Allocation}
\label{subsec:ppo_arch}
To address the high-dimensional hybrid decision space problem, we propose a transformer-based multi-head \ac{PPO} agent, as illustrated in Fig.~\ref{fig:Algorithm}. Specifically, the architecture consists of a shared encoder, two action-specific actor heads, and a shared critic, enabling joint optimization of continuous slice \ac{PRB} allocation and discrete target \ac{ASM} depth decisions. The main components are summarized as follows.
\begin{itemize}
    \item \textbf{\textit{Transformer-based shared encoder:}} The state $\mathbf{s}_{r,k}$, defined in \eqref{eq:final_state}, is processed by the shared transformer encoder to capture temporal dependencies in traffic, queue evolution, \ac{QoS} states, and potential inbound-\ac{MU} indicators. The same encoder is shared across multiple action heads, enabling a common policy representation while preserving RU-specific observations.
    \item \textbf{\textit{Hybrid multi-head actor:}} Since the joint action comprises both continuous resource allocation ratios $\boldsymbol{\eta}_{r,k}$ and discrete target \ac{ASM} $a_{r,k}$ depth, the actor employs separate action heads for the two action types. The continuous head generates the slice-specific \ac{PRB} allocation ratios $\boldsymbol{\eta}_{r,k}$, whereas the discrete head parameterizes a categorical distribution over the target \ac{ASM} depth $a_{r,k}\in\mathcal{S}_{\mathrm{ASM}}$. This separation allows the two action components to be optimized jointly while respecting their different statistical structures.
    \item \textbf{\textit{Shared critic:}} A common critic estimates the state value associated with the composite reward $R_{r,k}$, defined in \eqref{eq:reward_composite}. The resulting value estimate provides a common advantage signal for updating both the \ac{PRB} allocation and target \ac{ASM} decision heads, thereby coupling the two decisions through the same long-term objective.
\end{itemize}
The detailed network forward pass and the corresponding training procedure are described as follows.

\subsubsection{Action and value generation}
The local observation $\boldsymbol{s}_{r,k}$, defined in \eqref{eq:final_state}, is first processed by the shared transformer encoder \footnote{In \ac{O-RAN} deployments, the \ac{near-RT RIC} aggregates the observation vectors from multiple \acp{RU} into a single mini-batch to execute highly efficient parallel inference, improving inference efficiency under the parameter-shared architecture.}. Leveraging the multi-head self-attention mechanism, the encoder extracts a context-aware feature representation $\boldsymbol{h}_{r,k} = f_{\psi}(\boldsymbol{s}_{r,k})$, where $\psi$ denotes the parameters of the shared encoder. The resulting representation is subsequently fed into both the actor and critic networks, facilitating robust feature reuse and reducing computational overhead.
The actor network $\pi_\theta$ comprises two action heads corresponding to the discrete target ASM depth and slice \ac{PRB} allocation decisions as follows.
\begin{itemize}
    \item \textbf{\textit{Discrete head for target ASM decision:}} This head outputs the logits for a \textit{categorical distribution}. The target \ac{ASM} $a_{r,k}$ is sampled according to the probability mass function as
    \begin{equation} \label{eq:sample_asm_action}
        a_{r,k} \sim \text{Categorical}(\pi^a_\theta(\boldsymbol{h}_{r,k})),
    \end{equation}
    where $\theta$ denotes the parameters of the actor network.
    \item \textbf{\textit{Continuous head for slice \ac{PRB} allocation:}} To handle the continuous \ac{PRB} allocation, this head outputs two strictly positive shape parameter vectors, $\boldsymbol{\alpha}_{r,k}$ and $\boldsymbol{\beta}_{r,k}$, through a \textit{Softplus activation}. These parameters define $J$ independent \textit{Beta distributions} from which the raw proportional variables $\tilde{\eta}_{r,j,k}$ are sampled as
        \begin{equation} \label{eq:sample_rb_action}
            \tilde{\eta}_{r,j,k} \sim \text{Beta}(\alpha_{r,j,k}, \beta_{r,j,k}), \quad \forall j \in \{1, \ldots, J\}.
        \end{equation}
        Subsequently, to strictly satisfy the fundamental resource capacity constraint, these independent raw samples are explicitly normalized across all slices to formulate the final \ac{PRB} allocation ratio vector for the $j$-th slice as
        \begin{equation} \label{eq:normalize_rb_policy}
            \eta_{r,j,k} = \frac{\tilde{\eta}_{r,j,k}}{\sum_{j^{'}=1}^J \tilde{\eta}_{r,j^{'},k}},
        \end{equation}
\end{itemize}

Meanwhile, the critic network $V_{\phi}$ estimates the value of the state $s_{r,k}$ based on the encoded representation $\boldsymbol{h}_{r,k}$, which can be expressed as
\begin{equation}
    V_\phi(s_{r,k}) = V_{\phi}(\boldsymbol{h}_{r,k}),
\end{equation}
where $\phi$ denotes the parameters of the critic network.
  
\subsubsection{Network optimization}
During each rollout, the \ac{PPO} agent interacts with the network environment to collect on-policy trajectories of all \acp{RU}. For the $r$-th RU, the rollout trajectory over $K$ consecutive control intervals is denoted by
\begin{equation}
\mathcal{B}_r = \left\{
\left\langle
\mathbf{s}_{r,k},
\tilde{\mathbf{A}}_{r,k},
\mathbf{A}_{r,k},
R_{r,k},
\mathbf{s}_{r,k+1}
\right\rangle
\right\}_{k=1}^{K},
\end{equation}
where $\tilde{\mathbf{A}}_{r,k}=\{\tilde{\boldsymbol{\eta}}_{r,k},a_{r,k}\}$ denotes the stochastic action sampled from the actor policy, whereas $\mathbf{A}_{r,k}=\{\boldsymbol{\eta}_{r,k},a_{r,k}\}$ denotes the corresponding action executed in the environment after normalizing the continuous component.


The trajectories collected from all \acp{RU} are stored in a temporary on-policy rollout buffer. For notational simplicity, we omit the \ac{RU} index in the following. The \ac{GAE} is first computed independently along each \ac{RU} trajectory to preserve temporal consistency, given by
\begin{equation}
\label{eq:gae}
\hat{A}_{k} = \sum_{l=0}^{K-k} (\gamma\lambda_{\mathrm{gae}})^{l}\, \delta_{k+l},
\end{equation}
where $\delta_{k} = R_{k} + \gamma V_{\phi_{\mathrm{old}}}(\mathbf{s}_{k+1}) - V_{\phi_{\mathrm{old}}}(\mathbf{s}_{k})$ is the \ac{TD} error, $\gamma$ is the discount factor, and $\lambda_{\mathrm{gae}}$ is the \ac{GAE} decay parameter. The resulting samples from all \acp{RU} are then pooled to optimize the shared actor and critic networks, and we use $i$ to index the pooled samples in the following.
\rblue{Note that the parameter-shared training with per-\ac{RU} rewards is an approximate approach to solve the problem in~\eqref{eq:obj_func}. We adopt it since all \acp{RU} share the same policy, whose dimension is thus independent of $R$, and the samples collected from all \acp{RU} can be pooled to improve the sample efficiency.}

Due to the nature of our hybrid action space, the joint probability ratio of the composite action $\tilde{\mathbf{A}}_i = \{ \tilde{\boldsymbol{\eta}}_i, a_i \}$ is mathematically factorized as $\rho_i(\theta) = \frac{\pi_\theta(a_i|\mathbf{s}_i) \pi_\theta(\tilde{\boldsymbol{\eta}}_i|\mathbf{s}_i)}{\pi_{\theta_{\mathrm{old}}} (a_i|\mathbf{s}_i) \pi_{\theta_{\mathrm{old}}} (\tilde{\boldsymbol{\eta}}_i|\mathbf{s}_i)}$. Accordingly, the policy surrogate loss $\mathcal{L}_{a}(\theta)$ with pessimistic clipping is formulated as
\begin{equation}
    \mathcal{L}_{a}(\theta) = -\mathbb{E}_{i \in \mathcal{B}} \left[ \min\!\left( \rho_i(\theta)\hat{A}_i, \; \mathrm{clip}(\rho_i(\theta), 1-\epsilon, 1+\epsilon)\hat{A}_i \right) \right],
\end{equation}
where $\epsilon$ is the clipping hyperparameter. It limits the deviation between the new and old policies, thereby preventing excessively large updates and improving training stability. Simultaneously, the critic network is optimized by minimizing the \ac{MSE} loss $\mathcal{L}_{c}(\phi)$, defined by
\begin{equation} \label{eq:critic_loss}
    \mathcal{L}_{c}(\phi) = \mathbb{E}_{i \in \mathcal{B}} \left[ \left( V_\phi(\mathbf{s}_i) - V_i^{\mathrm{target}} \right)^2 \right],
\end{equation}
where $V_i^{\mathrm{target}} = \hat{A}_i + V_{\phi_{\mathrm{old}}}(\mathbf{s}_i)$ represents the target return.

Furthermore, to encourage action-space exploration and prevent premature convergence, the total entropy bonus of the hybrid actor is calculated by aggregating the discrete and continuous branches: $\mathcal{H}(\pi_\theta) = \mathcal{H}(\pi_\theta^{a}) + \mathcal{H}(\pi_\theta^{\tilde{\eta}})$. Here, $\mathcal{H}(\pi_\theta^{a})$ and $\mathcal{H}(\pi_\theta^{\tilde{\eta}})$ quantify the exploration levels of the target \ac{ASM} decisions and the slice \ac{PRB} allocation, respectively. Finally, the unified composite loss function to be minimized is defined as
\begin{equation} \label{eq:total_loss}
    \mathcal{L}(\theta, \phi, \psi ) = \mathcal{L}_{a}(\theta) + c_1 \mathcal{L}_{c}(\phi) - c_2 \mathcal{H}(\pi_\theta),
\end{equation}
where $c_1$ and $c_2$ are the value function and entropy weighting coefficients, respectively. A linear \textit{entropy decay} scheduler is applied to $c_2$ to dynamically balance early-stage exploration and late-stage exploitation.

\subsubsection{Lagrangian update}
To effectively improve compliance with the \ac{QoS} constraints, the Lagrangian multipliers $\lambda_{j}$ are updated at the end of each training episode via subgradient ascent as
\begin{equation} \label{eq:lagrangian_multipliers}
    \lambda_{j}(e+1) = \left[ \lambda_{j}(e) + \beta_{\lambda} \cdot \left(\bar{V}_{j}(e) - \xi_j\right) \right]_{\lambda_{\min}}^{\lambda_{\max}},
\end{equation}
where $e$ is the episode index, $\beta_{\lambda}$ is the stride length, $\bar{V}_{j}^{(e)}$ is the observed mean violation (aggregated across all RUs for the $j$-th slice), and $\xi_j$ is the acceptable violation tolerance. The operator $[\cdot]_{\min}^{\max}$ ensures numerical stability. \rblue{When \eqref{eq:QoS} is infeasible, $\lambda_j$ saturates at $\lambda_{\max}$ and the policy reduces the aggregate violation.}
They therefore provide a network-level training signal that calibrates the QoS-energy trade-off of the common policy.


\subsection{Smaller-Timescale RU ASM Execution and Intra-Slice PRB Scheduling}
Guided by the slice \ac{PRB} proportions $\boldsymbol{\eta}_{r,k}$ and the target \ac{ASM} depth $a_{r,k}$ determined by the \ac{near-RT RIC} at the larger timescale, the local executor at each \ac{DU} performs \ac{RU} \ac{ASM} management and intra-slice \ac{PRB} scheduling at each slot. To meet strict latency constraints without introducing heavy computational overhead, we employ rule-based algorithms utilizing buffer status and packet latency information.

\subsubsection{Buffer-aware \ac{RU} \ac{ASM} Executor}
Unlike idealized sleep models that assume state transitions without delay, the proposed framework explicitly captures \ac{RU} transition latency, which is essential for realistically evaluating time-sensitive performance. Specifically, the operation of each \ac{RU} is modeled as a \ac{FSM} with four states, i.e., $\mathcal{S}_{\mathrm{FSM}} = \{\text{ACTIVE}, \text{SLEEP}, \text{WAKEUP}, \text{TOSLEEP}\}$. Here, \text{ACTIVE} denotes the idle state, whereas \text{SLEEP} corresponds to the specific \ac{ASM} level ($a_{r,k} \in \{1,2,3\}$) selected by the \ac{PPO} agent in near-RT RIC.

The state transitions are governed by a traffic-aware logic.
\begin{itemize}
    \item \textit{Activation (SLEEP $\to$ WAKEUP $\to$ ACTIVE):} Let $b_r^{\mathrm{total}}[t]$ denote the total number of backlogged bits in the \ac{RU} buffers at slot $t$.
    If the buffer occupancy $b_r^{\mathrm{total}}[t] > 0$, the \ac{RU} initiates the wake-up process. This transition incurs a mandatory delay of $\delta^{\text{switch}}_{s}$ (determined by the sleep mode $a_{r,k}$, see Table \ref{tab:ASM}). During this WAKEUP period, the \ac{RU} consumes transitional power, and the data transmission is temporarily blocked.
    \item \textit{Deactivation (ACTIVE $\to$ TOSLEEP $\to$ SLEEP):} 
    If $b_r^{\mathrm{total}}[t]=0$ and the selected target satisfies $a_{r,k}>0$, the RU initiates the transition toward the target ASM. After the corresponding transition interval, the RU enters SLEEP at the \ac{ASM} $a_{r,k}$ and remains there until new traffic triggers wake-up.
\end{itemize}
The \ac{FSM} determines the \ac{RU} state over the \ac{OFDM} symbols within each slot. Specifically, the binary state variable $z_{r,t,s}[n]$ (introduced in Section~\ref{sec:Network}) indicates that the \ac{RU} stays in the $s$-th \ac{ASM} state during the $n$-th \ac{OFDM} symbol of the $t$-th slot, defined as
\begin{align} 
&z_{r,t,s}[n] \label{eq:fsm_to_state}
\\
&=
\begin{cases}
1, &
\begin{aligned}
& (s=0 \land \text{FSM is in \textsc{Active}})\\
& \lor (\rblue{s=\hat{a}_{r}} \land \text{FSM is in \textsc{Sleep}})\\
& \lor (\rblue{s=\mathrm{tr}_{\hat{a}_{r}}} \land
\text{FSM is in \textsc{Tosleep} or \textsc{Wakeup}})
\end{aligned}\\
0, & \text{otherwise}. \nonumber
\end{cases}
\end{align} 
\red{where $\land$ and $\lor$ are the logical AND and OR operators, respectively}\rblue{, and $\hat{a}_r$ denotes the sleep depth of the ongoing sleep cycle, i.e., the target depth $a_{r,k}$ at the time when the \ac{FSM} last entered \textsc{Tosleep}}.
\rblue{Notably, the \ac{FSM} only switches between \textsc{Active} and \textsc{Sleep} through \textsc{Tosleep} or \textsc{Wakeup}, and each of these transitional states is held for $L_{\hat{a}_r}$ symbols. Therefore, the state trajectory $\mathbf{Z}$ produced by \eqref{eq:fsm_to_state} satisfies the transition constraints \eqref{eq:c_trans_path}--\eqref{eq:c_trans_wake} of problem $\mathcal{P}$ by construction.} 
%
Accordingly, downlink \ac{PRB} allocation is permitted during \ac{OFDM} symbols only when
$z_{r,t,0}[n]=1$.

\subsubsection{Slicing-constrained \ac{EDF} Scheduler}
We employ a slicing-constrained \ac{EDF} scheduler to translate the larger-timescale slice allocation decisions into symbol-level \ac{PRB} scheduling. At the $t$-th scheduling slot, the scheduler first identifies the OFDM symbols available for payload transmission according to the \ac{ASM} execution state, i.e., $z_{r,t,0}[n]=1$.

For each available OFDM symbol $n\in\mathcal{N}_t$, the instantaneous achievable rate of the $u$-th \ac{MU} on the $m$-th \ac{PRB} at the $r$-th \ac{RU} is denoted by $C_{u,r,m,t}[n]$.
Within each slice $j\in\mathcal{J}$, the \ac{HOL} packets of the $u$-th \ac{MU}, $u\in\mathcal{U}_{r,j,k}^{\mathrm{assoc}}$, are prioritized according to their remaining deadlines in ascending order.
Following the \ac{EDF} priority, the scheduler selects the \ac{MU} whose \ac{HOL} packet has the most stringent remaining deadline. For the selected \ac{MU}, the scheduler greedily assigns the currently available \ac{PRB} that provides the highest instantaneous achievable rate. \ac{PRB}s are successively allocated until the \ac{HOL} packet is completely served, the available \acp{PRB} in the current OFDM symbol are exhausted, or the slice-specific \ac{PRB} quota is reached. If the packet remains incomplete, its residual bits remain in the buffer and are considered in the subsequent available OFDM symbol.
The fine-grained scheduling decisions are constrained by the larger-timescale slice provisioning ratio $\eta_{r,j,k}$. Specifically, the per-symbol \ac{PRB} quota of the $j$-th slice at the $r$-th \ac{RU} is given by
\begin{equation}
\label{eq:rb_quota}
X_{r,j,k}^{\max}=\left\lfloor M\eta_{r,j,k} \right\rfloor ,
\end{equation}
and the corresponding allocation satisfies
\begin{equation}
\label{eq:symbol_slice_quota}
\sum_{m=1}^{M}
\sum_{u\in\mathcal{U}_{r,j,k}^{\mathrm{assoc}}} x_{u,r,m,t}[n] \leq X_{r,j,k}^{\max}, \quad \forall j,\; n\in\mathcal{N}_t.
\end{equation}

For OFDM symbols with $z_{r,t,0}[n]=0$, no \ac{PRB} allocation is permitted according to constraint~\eqref{eq:c_coupling}. Hence, the slot-level scheduler jointly respects the symbol-level \ac{ASM} availability and the per-symbol slice-specific resource quotas while prioritizing latency-critical packets.
The overall multi-timescale operation of the proposed \ac{MT-JAS} framework is summarized in
Algorithm~\ref{alg:cross_jas}.

\begin{algorithm}[t]
\caption{\ac{MT-JAS} Training and Execution Framework} 
\label{alg:cross_jas}
\textbf{Input:} Maximum episodes $E$, control intervals per episode $K$, slots per control interval $T$, QoS thresholds $\bar{\boldsymbol{\theta}}$. \\
\textbf{Initialize:} Transformer-based PPO actor $\pi_\theta$, critic $V_\phi$, and dynamic Lagrangian multipliers $\boldsymbol{\lambda} \leftarrow \boldsymbol{\lambda}_0$.
\begin{algorithmic}[1]
\For{each episode $e = 1, \dots, E$}
    \For{each control interval $k = 1, \dots, K$}
        \State \textit{\textbf{Larger-Timescale DRL Decision}}
        \State Observe the local state $\boldsymbol{s}_{r,k}$ for the $r$-th \ac{RU}.
        \State Extract shared features: $\boldsymbol{h}_{r,k} \leftarrow f_{\psi}(\boldsymbol{s}_{r,k})$.
        \State \algmultiline{Obtain the target \ac{ASM} depth $a_{r,k}$ and the slice \ac{PRB} allocation policy $\boldsymbol{\eta}_{r,k}$ according to \eqref{eq:sample_asm_action}--\eqref{eq:normalize_rb_policy}.}
        
        \For{each slot $t = 1, \dots, T$}
            \State \textit{\textbf{Smaller-Timescale Execution}}
            \State \algmultiline{\textbf{Phase 1: Buffer-aware \ac{RU} \ac{ASM}  Executor}}
            \State \algmultiline{Update the \ac{FSM} according to $b_r^{\mathrm{total}}[t]$, target \ac{ASM} $a_{r,k}$, and the remaining transition time.}
            \State \algmultiline{Obtain the symbol-level RU states $z_{r,t,s}[n]$ for all $n\in\mathcal{N}_t$.}
            
            \State \algmultiline{\textbf{Phase 2: Slicing-constrained EDF scheduling}}
            \For{each OFDM symbol $n\in\mathcal{N}_t$}
                \If{$z_{r,t,0}[n]=1$}
                    \State \algmultiline{Calculate instantaneous achievable rates $C_{u,r,m,t}[n]$.}
                    \For{each slice $j \in \mathcal{J}$}
                        \State \algmultiline{Sort associated \acp{MU} according to the deadlines of their \ac{HOL} packets in ascending order.}
                        \ForML{each \ac{MU}'s \ac{HOL} packet in the $j$-th slice}
                            \State \algmultiline{Allocate the best available \acp{PRB} until the packet is transmitted or the quota $\lfloor M \cdot \eta_{r,j,k} \rfloor$ is exhausted.}
                        \EndFor
                    \EndFor
                \EndIf
            \EndFor
        \EndFor
        \State \algmultiline{Compute composite reward $R_{r,k}$ via Eq. \eqref{eq:reward_composite}.}
        \State \algmultiline{Store transition $(\mathbf{s}_{r,k}, \tilde{\mathbf{A}}_{r,k}, \mathbf{A}_{r,k}, R_{r,k}, \mathbf{s}_{r,k+1})$ in the on-policy rollout buffer.}
    \EndFor
    
    \State \textit{\textbf{Model Optimization and Dual Update}}
    \State \algmultiline{Compute \ac{GAE} independently along each \ac{RU} trajectory.}
    \State \algmultiline{Pool the resulting samples and update actor $\theta$ and critic $\phi$ using \eqref{eq:total_loss}.}

    \For{each slice $j\in\mathcal{J}$}
        \State \algmultiline{Compute the episode-level mean \ac{QoS} violation $\bar{V}_{j}(e)$.}
        \State \algmultiline{Update $\lambda_j$ according to \eqref{eq:lagrangian_multipliers}.}
    \EndFor
\EndFor
\end{algorithmic}
\end{algorithm}

\subsection{Computational Complexity Analysis}
The computational overhead of the proposed \ac{MT-JAS} framework is naturally decoupled into two timescales, namely the \ac{PPO} inference executed at the \ac{near-RT RIC} at the larger timescale, and the \ac{ASM} execution and \ac{PRB} scheduling performed in the \ac{MAC} layer of each \ac{DU} at the smaller timescale.

\textbf{1) Larger-Timescale Inference Complexity at Near-RT RIC:} the \ac{PPO} agent performs a single forward pass at each control interval. The computational bottleneck lies in the transformer-based encoder, which processes a historical observation window of $W$ control intervals. Let $d$ denote the transformer embedding dimension. The self-attention operation incurs a complexity of $\mathcal{O}(W^2d)$, while the position-wise feed-forward layers incur $\mathcal{O}(Wd^2)$ when their hidden dimension scales proportionally with $d$. 
The subsequent actor and critic heads introduce an additional complexity of $\mathcal{O}(d^2+Jd)$, where the term $Jd$ accounts for the slice-specific continuous action outputs. Hence, the inference complexity of each \ac{RU} is $\mathcal{O} \left( W^2d + Wd^2 + d^2 + Jd \right)$.
When the \ac{near-RT RIC} jointly processes multiple \acp{RU} in a mini-batch, the total arithmetic cost scales linearly with $R$, while the end-to-end inference latency still benefits from parallel execution.

\textbf{2) Smaller-Timescale Execution Complexity at DU:} The local \ac{ASM} executor updates the \ac{FSM} according to the current buffer occupancy, target ASM depth, and transition timer at each scheduling slot. 
The state-transition decision itself requires $\mathcal{O}(1)$ operations, while constructing the symbol-level RU state indicators $z_{r,t,s}[n]$ requires at most $\mathcal{O}(|\mathcal{N}_t|)$ operations.
For intra-slice \ac{PRB} scheduling, let $U_{r,j}=|\mathcal{U}_{r,j}|$ denote the number of active \acp{MU} in slice $j$. Sorting the \ac{HOL} packets according to their remaining deadlines requires $\mathcal{O} \left(\sum_{j=1}^{J} U_{r,j}\log U_{r,j} \right)$ operations for each scheduled OFDM symbol.
The channel-aware \ac{PRB} evaluation and greedy assignment require at most $\mathcal{O}(U_r M)$ operations per symbol, where $U_r=\sum_j U_{r,j}$.
Therefore, for a slot containing $|\mathcal{N}_t|$ OFDM symbols, the overall per-RU slot-level scheduling complexity is
$\mathcal{O} \left( |\mathcal{N}_t| + |\mathcal{N}_t|
\left[ \sum_{j=1}^{J} U_{r,j}\log U_{r,j} + U_r M \right] \right).
$

\section{Simulation Setup and Performance Evaluation}
\label{sec:simulation}
In this section, 
we evaluate the proposed \ac{MT-JAS} framework with NVIDIA Sionna library \cite{sionna}. The propagation environment follows the 3GPP TR~38.901 Urban Micro (UMi) Street Canyon channel model \cite{3gpp.38.901}, incorporating path loss, shadow fading, and time-varying channel conditions. To enable efficient multi-cell training and repeated evaluation, the simulator employs a reduced-size OFDM resource grid with a Fast Fourier Transform (FFT) size of 128.\footnote{The reduced grid serves as a system-level frequency-resource abstraction and is not intended to reproduce a specific NR carrier-bandwidth configuration. The proposed controller determines normalized slice resource shares, which are subsequently mapped to actual NR PRBs in the OAI-based \ac{ASM} emulation.} The subcarrier spacing is set to 15~kHz.
We consider a multi-cell deployment in which multiple
\acp{RU} operate over the same 3.5~GHz carrier and reuse the available frequency resources. \acp{MU} are distributed across the considered coverage region and dynamically associate with the serving \ac{RU}, resulting in heterogeneous channel
conditions across \acp{MU}.

Two network slices are considered with distinct traffic characteristics, latency targets, and \ac{RSR} requirements. The \acp{MU} in Slice~1 generate \textit{high-volume stochastic broadband traffic}, whereas those in Slice~2 generate \textit{low-payload periodic traffic} with a more stringent latency requirement. This configuration enables the evaluation of how \ac{MT-JAS} jointly adapts the \ac{ASM} and \ac{PRB} scheduling in response to heterogeneous traffic dynamics and \ac{QoS} requirements.
The corresponding traffic parameters are summarized in
Table~\ref{tab:packet_profile}.

\begin{table*}[t]
    \centering
    \caption{Default Traffic Models and Swept Parameters}
    \label{tab:packet_profile}
    \small
    \setlength{\tabcolsep}{5pt}
    \renewcommand{\arraystretch}{1.2}
    \begin{tabular}{@{}l l l l l@{}}
    \toprule
    \textbf{Slice type} & \textbf{Payload size model} & \textbf{Inter-arrival-time model / sweep} & \textbf{Latency-target} & 
    \textbf{\ac{RSR} Requirement $\bar{\theta}$}\\
    \midrule
    \makecell[l]{\textbf{Slice 1}\\(Stochastic broadband)}
    & \makecell[l]{Log-normal\\(mean $\approx 100$ kbits)}
    & \makecell[l]{Gaussian, default $\mathcal{N}(300, 60^2)$ ms\\Sweep: $[200, 300, 400]$ ms}
    & \makecell[l]{Default 50 ms}
    & \makecell[l]{$0.85$} \\
    \makecell[l]{\textbf{Slice 2}\\(Periodic mission-critical)}
    & \makecell[l]{Constant\\$300$ bits}
    & \makecell[l]{Deterministic 12~ms \\Sweep: $[6, 8, 10, 12]$ ms}
    & \makecell[l]{Default 10 ms} 
    & \makecell[l]{$0.95$} \\
    \bottomrule
    \end{tabular}
\end{table*}

Unless otherwise specified, all reported results are averaged over $50$ independent simulation runs with different random seeds.
To evaluate the benefit of jointly controlling network slicing and \ac{ASM}, we compare the proposed \ac{MT-JAS} framework with the following decoupled baselines.
\begin{itemize}
    \item \textbf{Slice-only \cite{lu2024multi}:} The \ac{ASM} function is deactivated, meaning the \acp{RU} remain in the idle state across all time slots. The \ac{PPO} agent focuses exclusively on optimizing the slice \ac{PRB} allocation $\boldsymbol{\eta}$ to maximize the \acp{RSR}. This scheme serves as a capacity-oriented but energy-intensive benchmark for decoupled control. 
    \item \textbf{\ac{ASM}-only \rblue{\cite{lozano2025kairos}}, ~\cite{razzac2023advanced}:} The inter-slice \ac{PRB} allocation ratios are fixed to equal allocation, while the \ac{PPO} agent optimizes only the target ASM depth $a_{r,k}$. \rblue{Similar to \cite{razzac2023advanced}, this baseline adapts the \ac{ASM} without slice-level \ac{PRB} provisioning, and thus} isolates the effect of dynamic ASM control without adaptive slice provisioning.\footnote{\rblue{The \ac{ASM}-only baseline is related to Kairos~\cite{lozano2025kairos}, which focuses on \ac{ASM} control, while the radio resources are allocated to users by a legacy MAC-layer scheduler. Note that the results of this baseline do not represent the performance of Kairos.}}
\end{itemize}
The key simulation parameters for the network topology, physical layer, and the \ac{PPO} agent are summarized in Table \ref{tab:sim_params}. For each swept parameter, all learning-based schemes are retrained under the corresponding traffic configuration.
\begin{table}[t]
    \centering
    \caption{Key simulation parameters}
    \label{tab:sim_params}
    \renewcommand{\arraystretch}{1.2} 
    \begin{tabular}{l l}
    \toprule
    \textbf{Parameter} & \textbf{Value} \\
    \midrule
    \multicolumn{2}{c}{\textit{Network topology}} \\
    Number of \acp{RU} & 3 \\
    Height of \acp{RU}  & 30 m \\
    Minimum inter-\ac{RU} distance & 150 m \\
    Height of \acp{MU}  & 1.5 m \\
    \ac{MU} mobility speed & $0.8 \sim 8$ m/s \\
    Control interval duration ($T_c$) & 200 ms \\
    Average number of \acp{MU} per cell & 8 \\
    \ac{RU} transmission power & 33 dBm \\
    \midrule
    \multicolumn{2}{c}{\textit{\ac{PPO} agent}} \\
    Learning rate & $3 \times 10^{-4}$ \\
    Discount factor ($\gamma$) & 0.99 \\
    Clip range ($\epsilon$) & 0.2 \\
    \bottomrule
    \end{tabular}
\end{table}

\subsection{Training Convergence and Ablation Study}
\begin{figure}[t]
     \centering
     \begin{subfigure}[b]{0.48\linewidth}
         \centering
         \includegraphics[width=\linewidth]{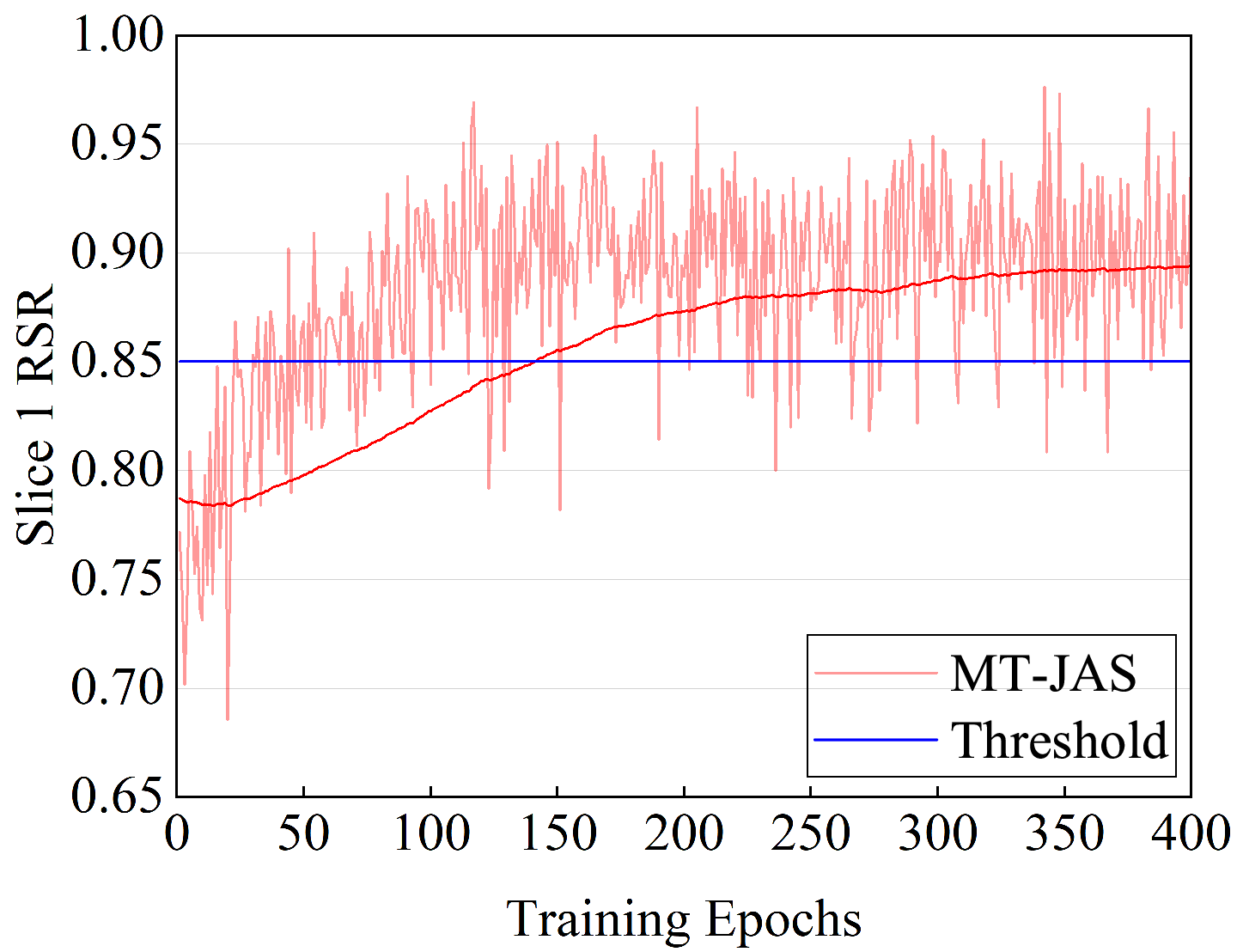}
         \caption{Training curve of Slice 1 \ac{RSR} for the proposed \ac{MT-JAS} framework}
         \label{fig:convergence_embb}
     \end{subfigure}
     \hfill
     \begin{subfigure}[b]{0.48\linewidth}
         \centering
         \includegraphics[width=\linewidth]{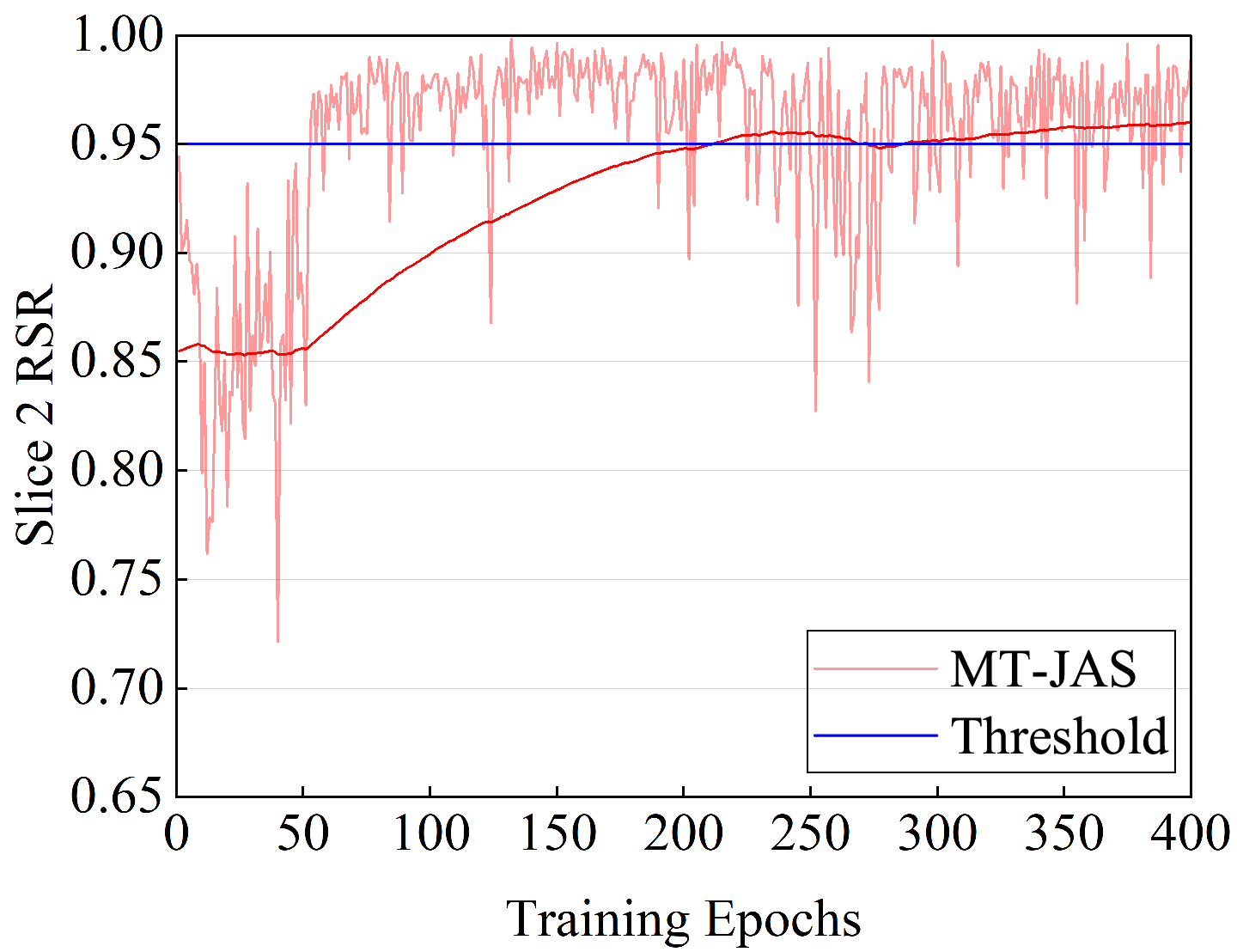}
         \caption{Training curve of slice 2 \ac{RSR} for the proposed \ac{MT-JAS} framework}
         \label{fig:convergence_urllc}
     \end{subfigure}
     
     \vspace{5pt}
     \begin{subfigure}[b]{0.48\linewidth}
         \centering
         \includegraphics[width=\linewidth]{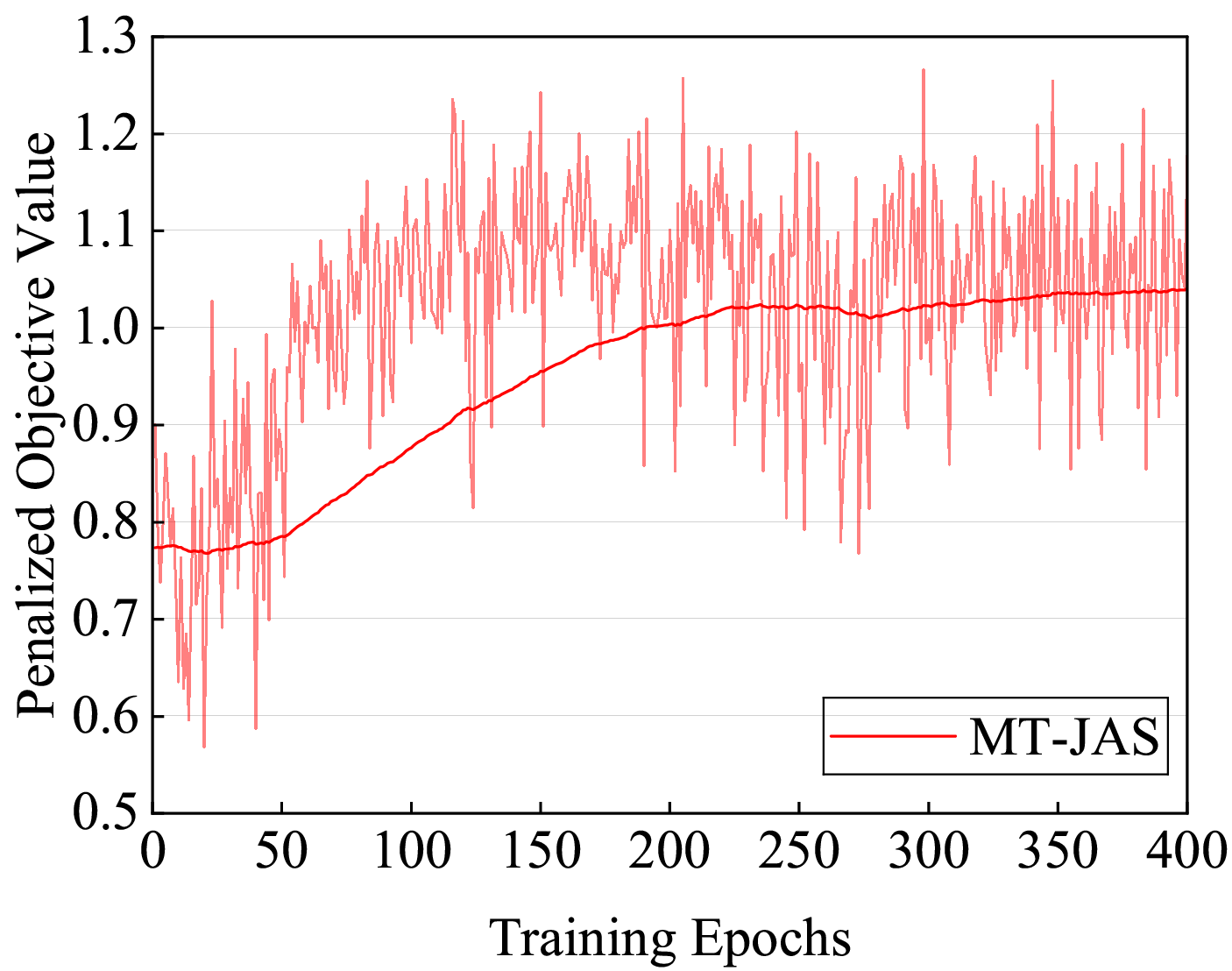}
         \caption{Training curve of the penalized objective for the proposed \ac{MT-JAS} framework}
         \label{fig:convergence_obj}
     \end{subfigure}
     \hfill
     \begin{subfigure}[b]{0.48\linewidth}
         \centering
         \includegraphics[width=\linewidth]{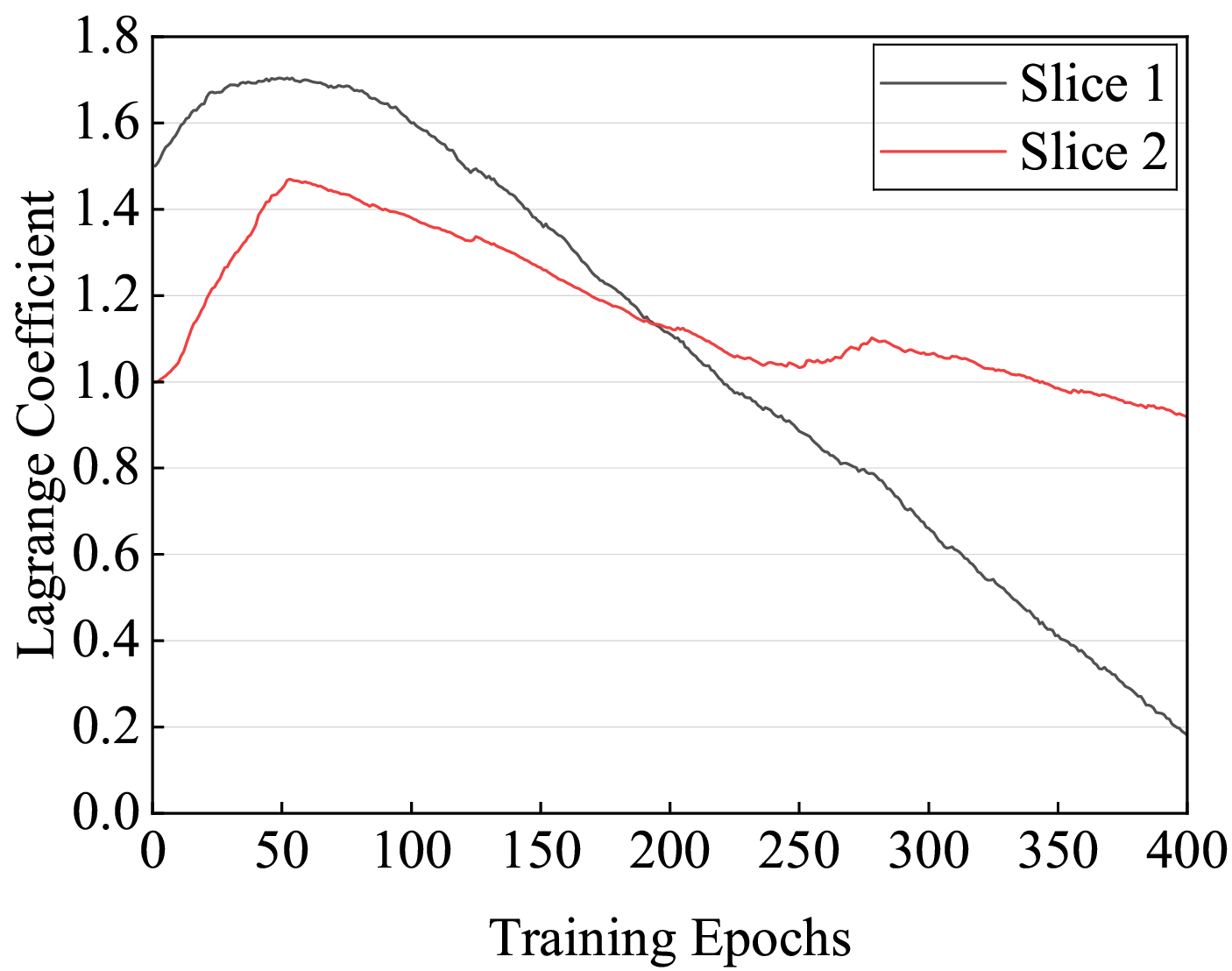}
         \caption{Training curve of Lagrangian multipliers for the proposed \ac{MT-JAS} framework}
         \label{fig:convergence_lag}
     \end{subfigure}
     
     \caption{Training curves of the proposed \ac{MT-JAS} framework, with $4$ \acp{MU}}
     \label{fig:convergence_analysis}
\end{figure}
Fig.~\ref{fig:convergence_analysis} illustrates the training dynamics of the proposed \ac{MT-JAS} framework over 400 epochs. As shown in Figs.~\ref{fig:convergence_embb} and \ref{fig:convergence_urllc}, the \ac{RSR} of both slices gradually improves during training. The smoothed \ac{RSR} of Slice~1 reaches its target after approximately 150 epochs, while that of Slice~2 approaches its target earlier and subsequently fluctuates around the required level. Moreover, the penalized objective, shown in Fig.~\ref{fig:convergence_obj}, increases during the early stage of training and becomes relatively stable in the later epochs, indicating that the learned policy reaches a steady operating region while balancing \ac{RSR} and energy efficiency. Furthermore, Fig.~\ref{fig:convergence_lag} shows the evolution of the Lagrangian multipliers associated with the slice-level \ac{RSR} constraints. During the early training stage, the multipliers increase as the corresponding \ac{RSR} constraints are frequently violated. As the \ac{RSR} improves, the multipliers gradually decrease, thereby reducing the penalty applied to already-satisfied constraints and allowing the policy to place greater emphasis on energy saving. 
An additional observation is the temporary increase in the Slice~2 multiplier around epochs 250--300. During the same period, the Slice~2 \ac{RSR} exhibits larger fluctuations and occasionally falls below its target.
Accordingly, the associated multiplier increases and strengthens the penalty on the corresponding \ac{RSR} violation. As the \ac{RSR} subsequently recovers, the multiplier decreases again. This behavior illustrates the adaptive constraint-regulation mechanism of the primal-dual learning framework, in which the penalty weights are continuously adjusted according to the observed constraint violations.

\begin{figure}[t]
     \centering
     \begin{subfigure}[b]{0.48\linewidth}
         \centering
         \includegraphics[width=\linewidth]{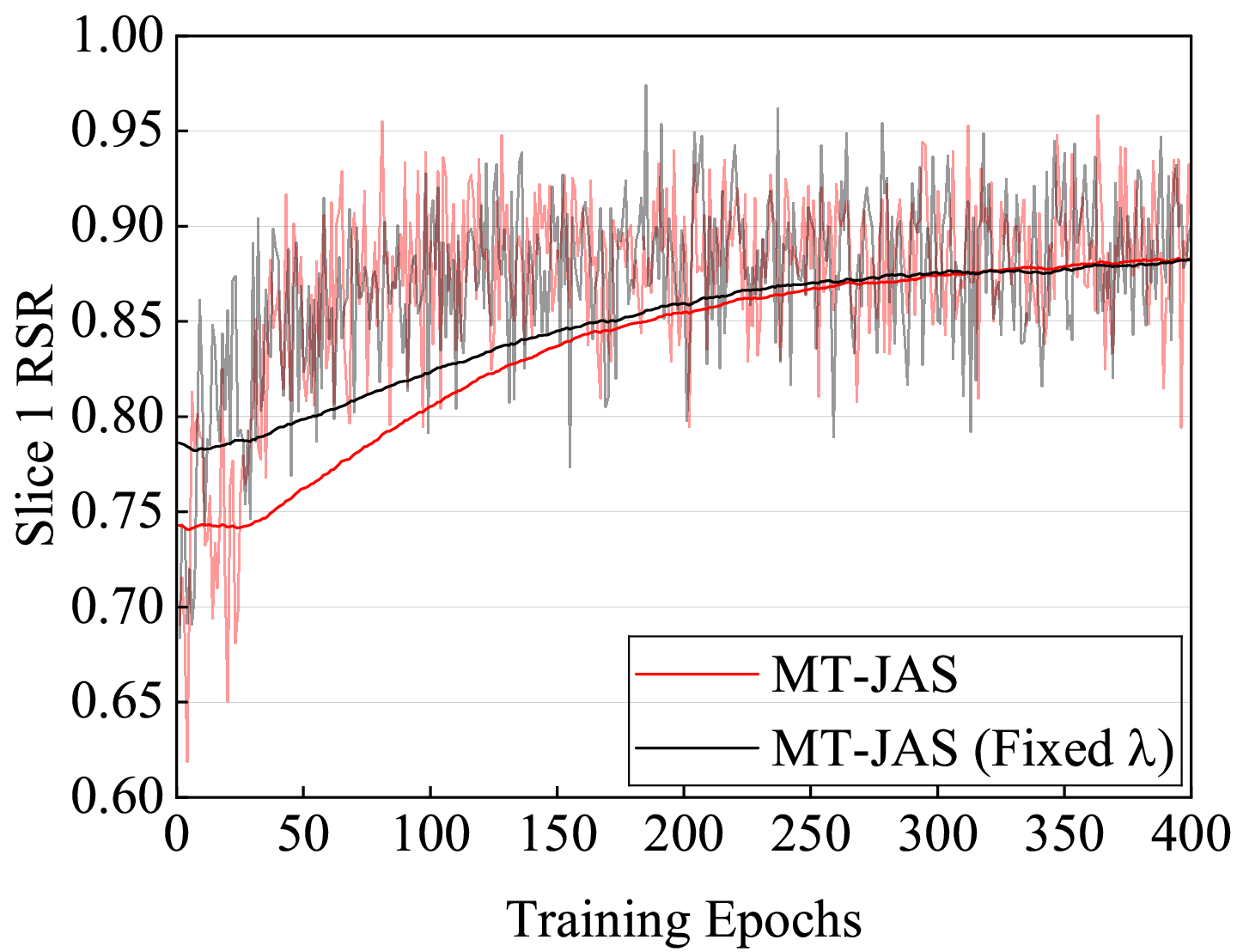}
         \caption{Training curve of Slice 1 \ac{RSR} for the proposed \ac{MT-JAS} framework and \ac{MT-JAS} (fixed $\lambda$) .}
         \label{fig:lag_embb}
     \end{subfigure}
     \hfill
     \begin{subfigure}[b]{0.48\linewidth}
         \centering
         \includegraphics[width=\linewidth]{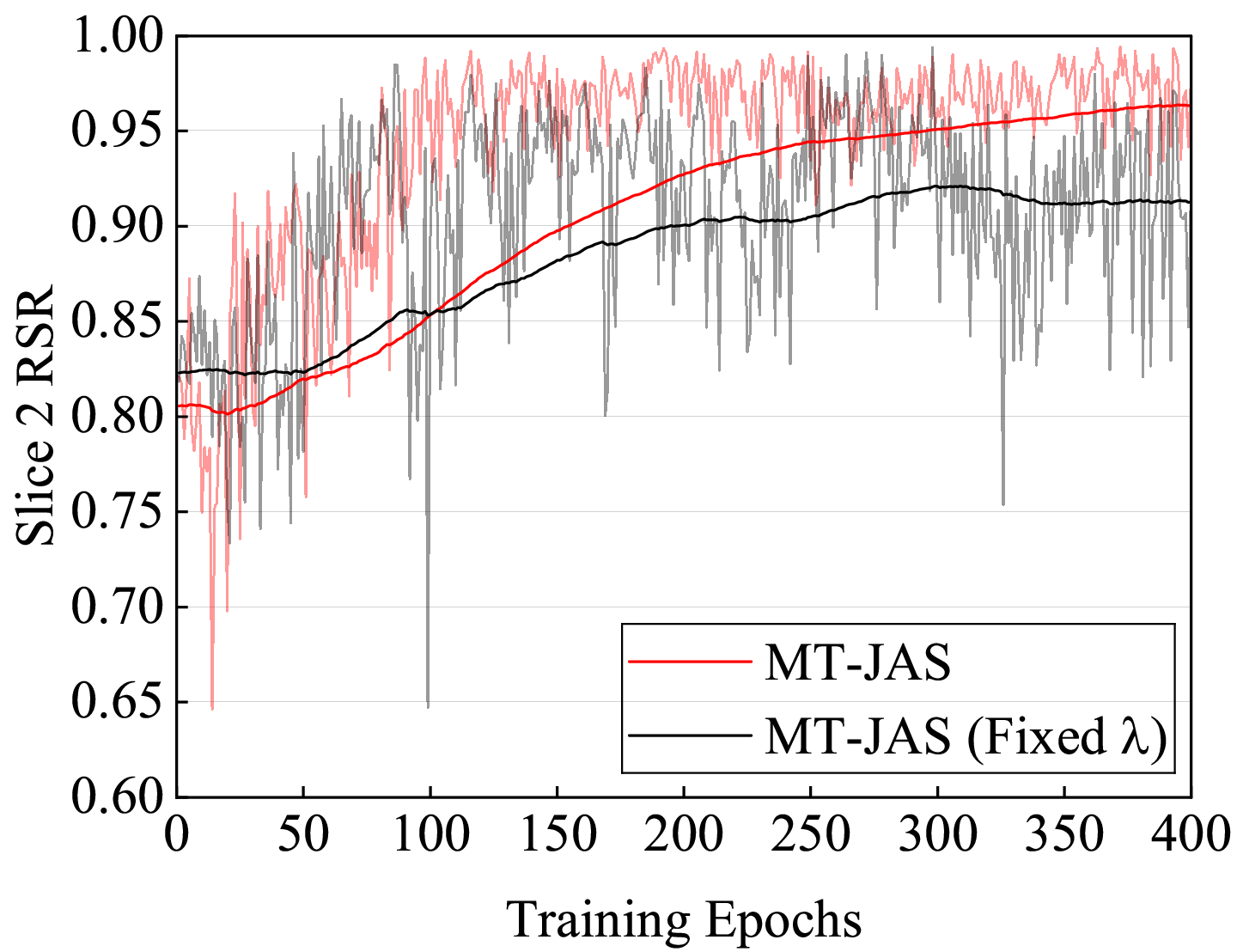}
         \caption{Training curve of slice 2 \ac{RSR} for the proposed \ac{MT-JAS} framework and \ac{MT-JAS} (fixed $\lambda$) .}
         \label{fig:lag_urllc}
     \end{subfigure}
     \caption{Training curves of the proposed \ac{MT-JAS} framework and \ac{MT-JAS} with fixed $\lambda$, i.e., \ac{MT-JAS} (Fixed $\lambda$).}
     \label{fig:lagrange_test}
\end{figure}
Figure~\ref{fig:lagrange_test} presents an ablation study of the dynamic Lagrangian mechanism by comparing the proposed \ac{MT-JAS} with \ac{MT-JAS} (Fixed $\lambda$), in which the Lagrangian multipliers remain constant throughout training.
As shown in Fig.~\ref{fig:lag_embb}, both schemes achieve a similar long-term Slice~1 \ac{RSR}, converging to approximately $88\%$. The fixed-$\lambda$ variant improves more rapidly during the early training stage, whereas the proposed dynamic scheme gradually closes the gap and reaches a comparable steady-state performance. 
This result indicates that dynamically adapting the multiplier provides only a limited long-term benefit under the considered traffic setting for Slice~1. A clearer difference is observed in Fig.~\ref{fig:lag_urllc} for the more delay-sensitive slice, i.e., Slice~2. The \ac{RSR} of \ac{MT-JAS} (Fixed $\lambda$) gradually saturates at approximately $91\%$ and exhibits persistent fluctuations during training. 
In contrast, the proposed \ac{MT-JAS} framework continues to improve and reaches approximately $96\%$. The dynamic multiplier allows the penalty associated with the Slice~2 \ac{RSR} constraint to be adjusted according to the observed violation level rather than being determined by a fixed penalty weight.
Specifically, when the \ac{RSR} constraint is violated, the dual update increases the corresponding multiplier, thereby placing greater emphasis on reducing subsequent violations. Once the constraint is satisfied, the multiplier can decrease accordingly. This adaptive adjustment provides a more responsive balance between \ac{RSR} satisfaction and energy saving, which is particularly beneficial for the stringent latency requirement of Slice~2. 
Overall, the ablation results demonstrate that the dynamic Lagrangian update mainly improves the ability of \ac{MT-JAS} to regulate the more stringent slice-level \ac{RSR} constraint.

\subsection{Performance Comparison}
\begin{figure}[t]
     \centering
     \begin{subfigure}[t]{0.24\textwidth}
         \centering
         \includegraphics[width=\textwidth]{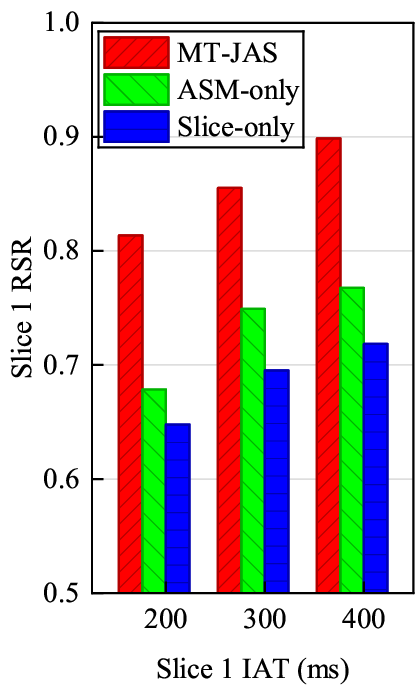}
         \caption{Slice 1 \ac{RSR} of the proposed and baseline methods as a function of Slice 1 IAT}
         \label{fig:embb_iat_a}
     \end{subfigure}
     \hfill
     \begin{subfigure}[t]{0.24\textwidth}
         \centering
         \includegraphics[width=\textwidth]{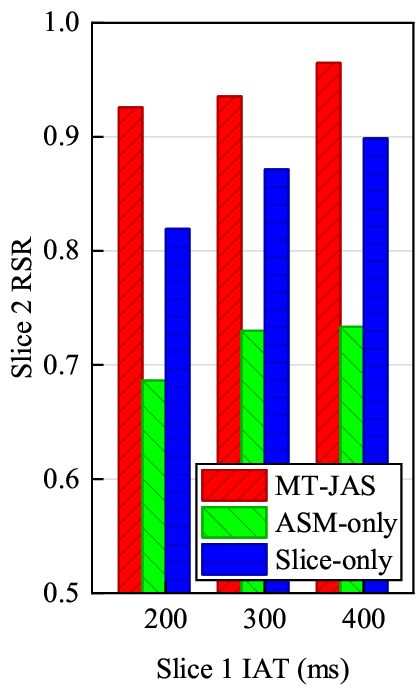}
         \caption{Slice 2 \ac{RSR} of the proposed and baseline methods as a function of Slice 1 IAT}
         \label{fig:embb_iat_b}
     \end{subfigure}
     \hfill
     \begin{subfigure}[t]{0.24\textwidth}
         \centering
         \includegraphics[width=\textwidth]{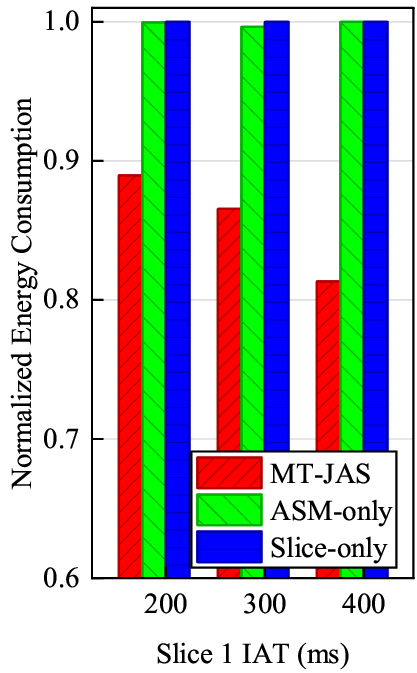}
         \caption{Normalized energy consumption of the proposed and baseline methods as a function of Slice 1 IAT}
         \label{fig:embb_iat_c}
     \end{subfigure}
     \hfill
     \begin{subfigure}[t]{0.24\textwidth}
         \centering
         \includegraphics[width=\textwidth]{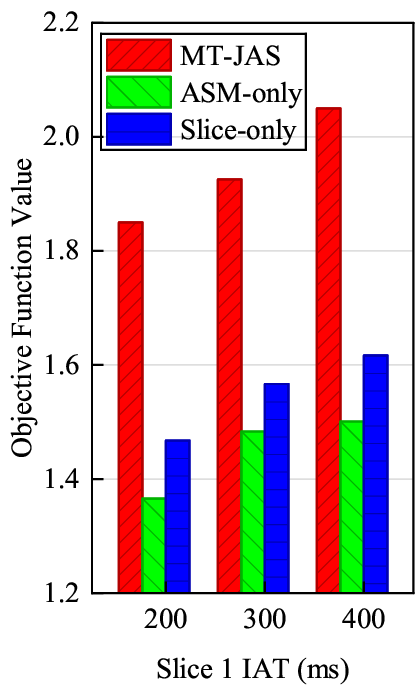}
         \caption{Objective function of the proposed and baseline methods as a function of Slice 1 IAT}
         \label{fig:embb_iat_d}
     \end{subfigure}
     
     \caption{Effect of Slice 1 IAT on the network performance.}
     \label{fig:embb_iat}
\end{figure}
As illustrated in Fig.~\ref{fig:embb_iat}, we evaluate the impact of the Slice~1 traffic load by varying its packet \ac{IAT} from 200 to 400~ms. A smaller \ac{IAT} corresponds to a higher offered load. As shown in Fig.~\ref{fig:embb_iat_a}, the Slice~1 \ac{RSR} increases for all schemes as the \ac{IAT} becomes larger, reflecting the reduced contention for radio resources.
Across all considered traffic loads, \ac{MT-JAS} achieves the highest Slice~1 \ac{RSR}. 
Fig.~\ref{fig:embb_iat_b} shows that \ac{MT-JAS} consistently maintains a higher Slice~2 \ac{RSR} than both baselines. Meanwhile, Fig.~\ref{fig:embb_iat_c} shows that the normalized energy consumption of \ac{MT-JAS} decreases as the Slice~1 \ac{IAT} increases, because the lighter traffic load creates more opportunities for deeper sleep mode and longer sleep periods. 
Consequently, \ac{MT-JAS} achieves the highest objective value over the entire \ac{IAT} range, as shown in Fig.~\ref{fig:embb_iat_d}. These results demonstrate that the proposed joint control can adapt both slice provisioning and \ac{ASM} operation to changing traffic loads, improving the overall tradeoff between \ac{QoS} satisfaction and energy consumption.

Moreover, Slice-only achieves a lower Slice~1 \ac{RSR} than \ac{MT-JAS} in Fig.~\ref{fig:embb_iat_a}, despite keeping all \acp{RU} continuously available. At a Slice~1 \ac{IAT} of 300~ms, Slice-only maintains a 100\% active-\ac{RU} ratio, whereas \ac{MT-JAS} reduces the average active-\ac{RU} ratio to 63.7\%. Accordingly, the median per-subcarrier inter-cell interference power experienced by the scheduled \acp{MU} decreases from $-87.5$~dBm under Slice-only to $-90.2$~dBm under \ac{MT-JAS}, i.e., a reduction of approximately 2.7~dB. This suggests that, under the adopted \rblue{fully loaded} interference model, the persistent co-channel interference of the always-on configuration can partially offset the benefit of continuous \ac{RU} availability. 

\begin{figure}[t]
     \centering
     \begin{subfigure}[t]{0.24\textwidth}
         \centering
         \includegraphics[width=\textwidth]{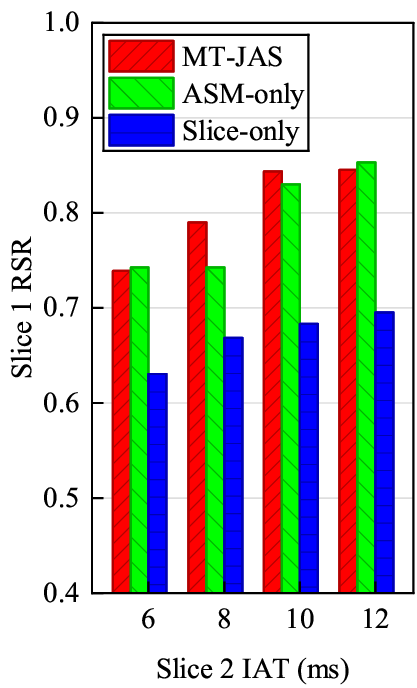}
         \caption{Slice 1 \ac{RSR} of the proposed and baseline methods as a function of Slice 2 IAT}
         \label{fig:urllc_iat_a}
     \end{subfigure}
     \hfill
     \begin{subfigure}[t]{0.24\textwidth}
         \centering
         \includegraphics[width=\textwidth]{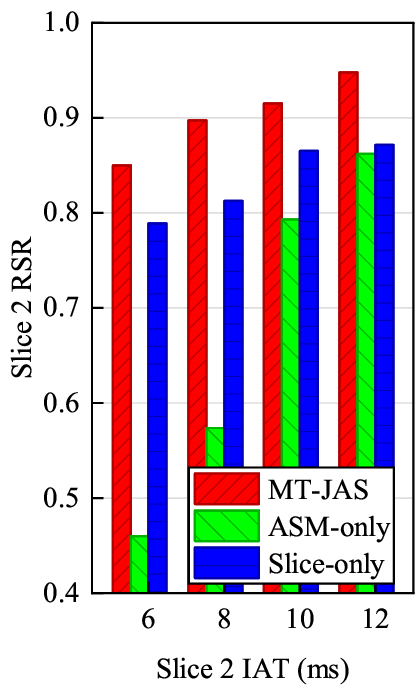}
         \caption{Slice 2 \ac{RSR} of the proposed and baseline methods as a function of Slice 2 IAT}
         \label{fig:urllc_iat_b}
     \end{subfigure}
     
     \begin{subfigure}[t]{0.24\textwidth}
        \vspace{0pt}
         \centering
         \includegraphics[width=\textwidth]{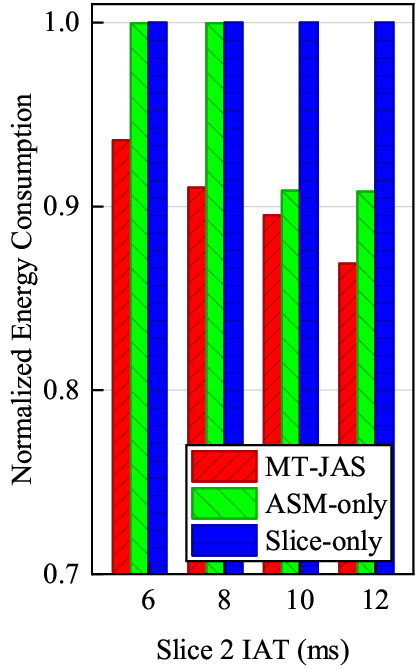}
         \caption{Normalized energy consumption of the proposed and baseline methods as a function of Slice 2 IAT}
         \label{fig:urllc_iat_c}
     \end{subfigure}
     \hfill
     \begin{subfigure}[t]{0.24\textwidth}
        \vspace{0pt}
         \centering
         \includegraphics[width=\textwidth]{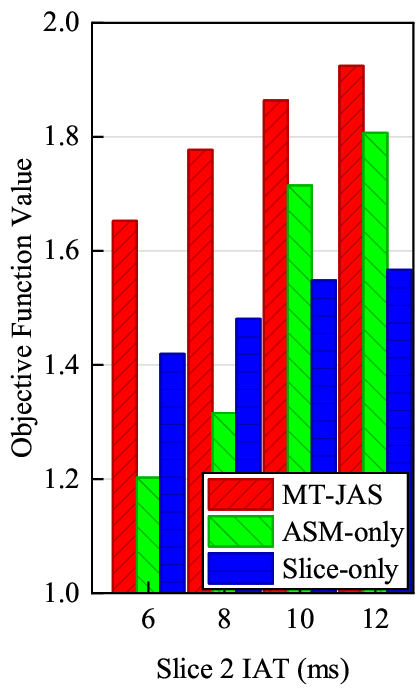}
         \caption{Objective function of the proposed and baseline methods as a function of Slice 2 IAT}
         \label{fig:urllc_iat_d}
     \end{subfigure}
     
     \caption{Effect of Slice 2 IAT on the network performance.}
     \label{fig:urllc_iat}
\end{figure}
As depicted in Fig.~\ref{fig:urllc_iat}, we investigate the impact of the Slice~2 traffic load by varying its packet \ac{IAT} from 6 to 12~ms. A shorter \ac{IAT} corresponds to a higher packet arrival rate and therefore imposes greater pressure on the latency-sensitive Slice~2 traffic. As shown in Fig.~\ref{fig:urllc_iat_b}, the performance degradation is particularly pronounced for the \ac{ASM}-only baseline under heavy load. At an \ac{IAT} of 6~ms, its Slice~2 \ac{RSR} drops below $50\%$, whereas the proposed \ac{MT-JAS} maintains an \ac{RSR} above $80\%$.
This gap arises from the fixed slice resource ratios of the \ac{ASM}-only baseline, which prevent it from reallocating resources from Slice~1 when the Slice~2 load increases.
Notably, Fig.~\ref{fig:urllc_iat_c} shows that the \ac{ASM}-only baseline remains almost continuously active at \acp{IAT} of 6 and 8~ms, with a normalized energy consumption close to 1. This suggests that, without adaptive slice provisioning, the learned sleep policy can mitigate \ac{QoS} violations only by largely disabling \ac{ASM}, which nevertheless fails to recover its Slice~2 \ac{RSR}.
In contrast, \ac{MT-JAS} jointly adapts the target \ac{ASM} depth and slice resource allocation, allocating a larger quota to Slice~2 and selecting shallower sleep depths when the Slice~2 \ac{RSR} constraint is violated. As a result, its normalized energy consumption increases moderately from $0.869$ to $0.936$ as the \ac{IAT} decreases from 12 to 6~ms, while remaining the lowest among all schemes over the entire \ac{IAT} range. Consequently, as shown in Fig.~\ref{fig:urllc_iat_d}, \ac{MT-JAS} consistently achieves the highest objective value, outperforming the \ac{ASM}-only baseline by up to $37.4\%$ at an \ac{IAT} of 6~ms, which indicates a more effective balance between slice-level \ac{QoS} satisfaction and energy consumption.

\begin{figure}[t]
     \centering
     \begin{subfigure}[t]{0.24\textwidth}
         \centering
         \includegraphics[width=\textwidth]{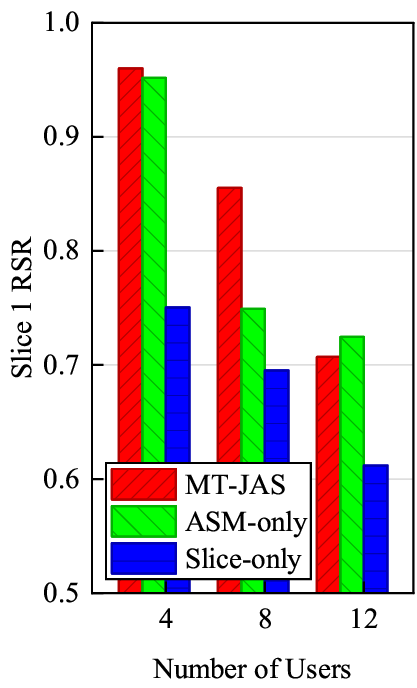}
         \caption{Slice 1 \ac{RSR} of the proposed and baseline methods as a function of the number of \acp{MU}}
         \label{fig:user_density_sa1}
     \end{subfigure}
     \hfill
     \begin{subfigure}[t]{0.24\textwidth}
         \centering
         \includegraphics[width=\textwidth]{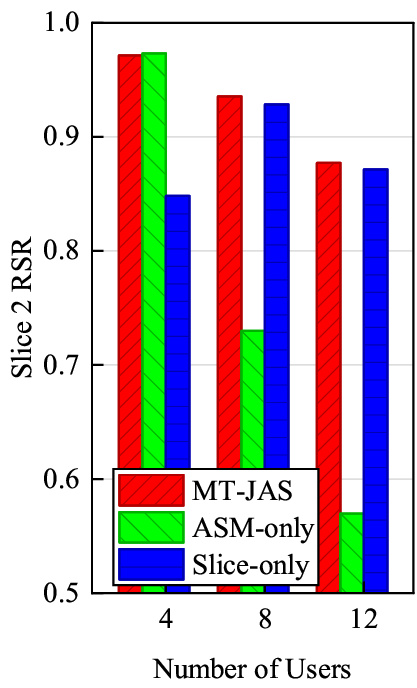}
         \caption{Slice 2 \ac{RSR} of the proposed and baseline methods as a function of the number of \acp{MU}}
         \label{fig:user_density_sa2}
     \end{subfigure}
     \hfill
     \begin{subfigure}[t]{0.24\textwidth}
         \centering
         \includegraphics[width=\textwidth]{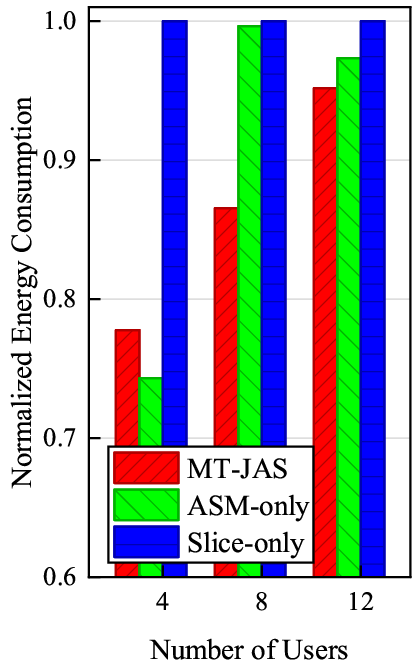}
         \caption{Normalized energy consumption of the proposed and baseline methods as a function of the number of \acp{MU}}
         \label{fig:user_density_energy}
     \end{subfigure}
     \hfill
     \begin{subfigure}[t]{0.24\textwidth}
         \centering
         \includegraphics[width=\textwidth]{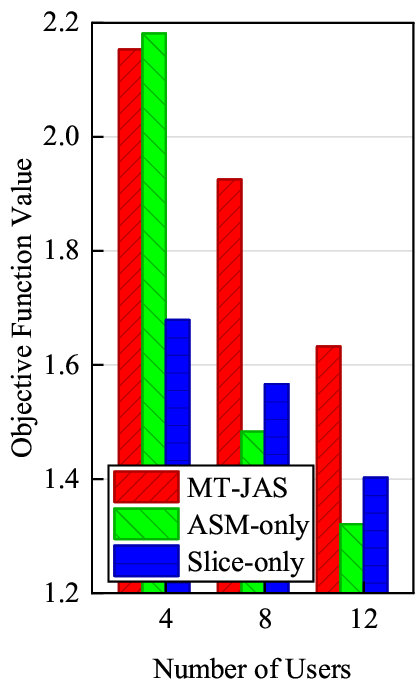}
         \caption{Objective function of the proposed and baseline methods as a function of the number of \acp{MU}}
         \label{fig:user_density_obj}
     \end{subfigure}
     
     \caption{Effect of the number of \acp{MU} on the network performance.}
     \label{fig:user_density}
\end{figure}
Finally, Fig.~\ref{fig:user_density} evaluates the performance of the proposed framework by varying the number of \acp{MU} per cell from sparse ($N=4$) to dense ($N=12$) deployments. 
As shown in Figs.~\ref{fig:user_density_sa1} and
\ref{fig:user_density_sa2}, increasing the \ac{MU} population generally reduces the \acp{RSR} of both slices because more \acp{MU} compete for the available radio resources.
Under the sparse setting, i.e., $4$ \acp{MU} per cell, the \ac{ASM}-only baseline achieves an objective value comparable to that of \ac{MT-JAS}, indicating that fixed slice provisioning is sufficient when the offered load is low. 
However, as the number of \acp{MU} increases, its performance degrades more rapidly. 
As shown in Fig.~\ref{fig:user_density_energy}, its normalized energy consumption approaches $1$ at 8 and 12 \acp{MU} per cell, i.e., the baseline largely disables \ac{ASM}, yet its fixed slice ratios still prevent it from adapting resource provisioning to the changing traffic demand. 
The Slice-only baseline avoids sleep-induced service interruptions by keeping all \acp{RU} in the idle state, but still exhibits lower Slice~1 \ac{RSR} than \ac{MT-JAS} across all considered \ac{MU} densities. Under the adopted \rblue{fully loaded} interference model, continuously active \acp{RU} also maintain persistent inter-cell interference, which can limit the benefit of the additional transmission opportunities as the network becomes more heavily loaded.
By contrast, \ac{MT-JAS} jointly adapts the target \ac{ASM} depth and slice resource allocation as the offered load increases. Although this joint control does not provide the highest objective value in the lightest-load case, its advantage becomes more pronounced as the user density increases. At $12$ \acp{MU} per cell, \ac{MT-JAS} achieves the highest objective value while maintaining competitive Slice~1 \ac{RSR} and the highest Slice~2 \ac{RSR} among the compared schemes. These results indicate that joint \ac{ASM} and slicing control becomes increasingly beneficial as resource contention intensifies.

Note that under heavy loads, i.e., a Slice 1 IAT of 200 ms, a Slice 2 IAT of at most 10 ms, or 12 MUs per cell, none of the compared schemes satisfies both \ac{RSR} thresholds in \eqref{eq:QoS}, suggesting that the constraints become infeasible with the available radio resources. In this regime, the dual update in \eqref{eq:lagrangian_multipliers} keeps increasing the multipliers of the violated constraints, so MT-JAS is driven toward an operating point that reduces the aggregate \ac{RSR} violation rather than one that strictly satisfies \eqref{eq:QoS}. Consequently, the reported gains under heavy loads should be interpreted as a reduction in constraint violation, rather than as guaranteed QoS satisfaction.

\subsection{OAI-Based ASM Emulation For Downlink Transmission}
\label{subsec:oai_asm_emulation}
\begin{figure*}[t]
    \centering
    \includegraphics[width=0.8\textwidth]{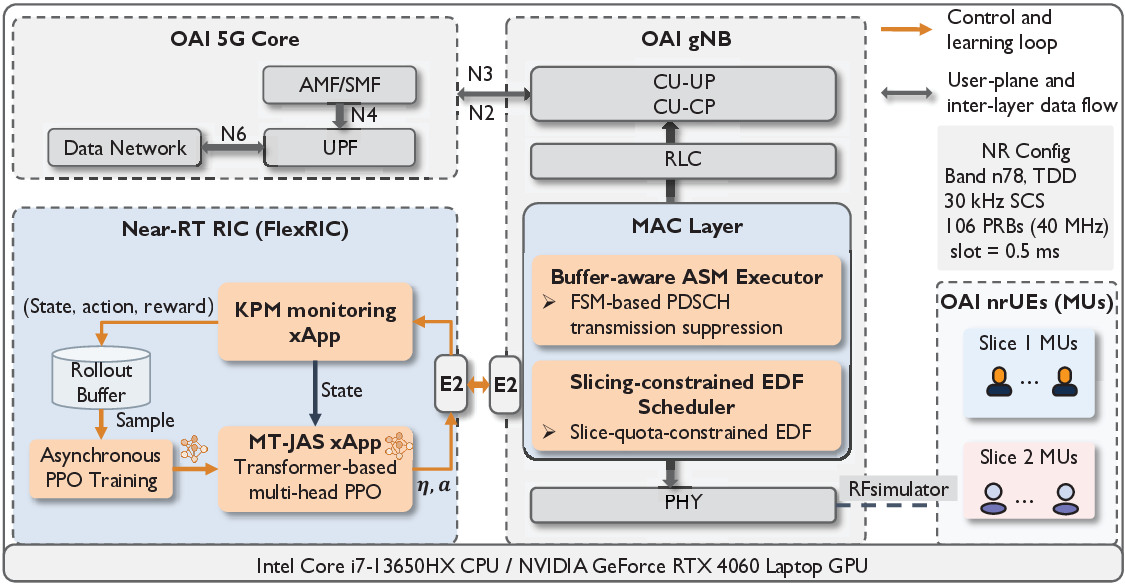}
    \caption{Architecture of the OAI/FlexRIC-based downlink ASM emulation platform.}
    \label{fig:OAI_implementation}
\end{figure*}
In this subsection, we validate the proposed \ac{MT-JAS} framework in an \ac{OAI}-based \cite{nikaein2014openairinterface} downlink \ac{ASM} emulation platform as illustrated in Fig. \ref{fig:OAI_implementation}. The goal is to demonstrate the potential of the proposed framework for deployment in a practical 5G stack, bridging the gap between simulation and protocol-stack implementation.
The platform comprises five \acp{MU} associated with two slices, connected to one \ac{gNB} through the \ac{RF} simulator, a containerized OAI 5G core, and a FlexRIC Near-RT RIC \cite{schmidt2021flexric}. 
The \ac{gNB} operates in band n78 with a 30~kHz SCS and 106 \acp{PRB}. Slice~1 \acp{MU} generate six datagrams every 250~ms, with packet sizes following a log-normal distribution with a mean of 8192~bytes, whereas Slice~2 \acp{MU} generate 300-byte periodic packets every 12~ms. The latency targets for Slices~1 and~2 are 30~ms and 19~ms, with satisfaction thresholds of 0.85 and 0.95, respectively.
The Near-RT RIC hosts a transformer-based multi-head \ac{PPO} agent as an xApp, which communicates with the \ac{gNB} through the E2 interface. 
All components are implemented on a laptop platform equipped with an Intel Core i7-13650HX CPU, 31~GiB of memory, and an NVIDIA GeForce RTX 4060 Laptop GPU with 8~GiB of memory, running Ubuntu 22.04.5 LTS. 
The software environment uses Python 3.11.7 and PyTorch 2.11.0, while the transformer-based \ac{PPO} policy is trained and performs inference on the GPU.

To emulate the \ac{ASM} behavior, we modified the \ac{gNB} \ac{MAC} scheduler as detailed below.
\begin{itemize}
    \item A buffer-aware \ac{FSM}-based \ac{ASM} executor is integrated into the \ac{gNB} \ac{MAC} scheduler with three sleep modes (ASM1--ASM3) and an idle state, and applies sleep transitions only in the downlink slots of the configured \ac{TDD} pattern. When the runtime state is \texttt{SLEEP}, \texttt{TOSLEEP}, or \texttt{WAKEUP}, the corresponding \ac{MU}-specific downlink scheduling path is skipped, preventing \ac{PDSCH} allocations and the associated downlink scheduling assignments from being generated through that path. Thus, the emulated sleep state affects packet service and queueing delay within the running stack, rather than modifying energy statistics alone.
    
    \item A slicing-constrained \ac{EDF}-based downlink scheduler is implemented on the \ac{gNB} \ac{MAC} layer. Within each slice, \ac{HOL} packets are served in ascending order of their remaining time to deadline, and \acp{PRB} are allocated until the corresponding slice quota is exhausted.
\end{itemize}
In this implementation, the uplink slots remain active so that uplink reception, \ac{HARQ} feedback, and the associated control signaling are not interrupted, and the downlink common and control signals are not muted. Consequently, the experiment validates the downlink scheduling behavior under a \ac{TDD}-aware virtual sleep model, rather than a complete \ac{RU} shutdown.

\begin{figure}[t]
     \vspace{5pt}
     \begin{subfigure}[t]{0.48\linewidth}
         \centering
         \includegraphics[width=\linewidth]{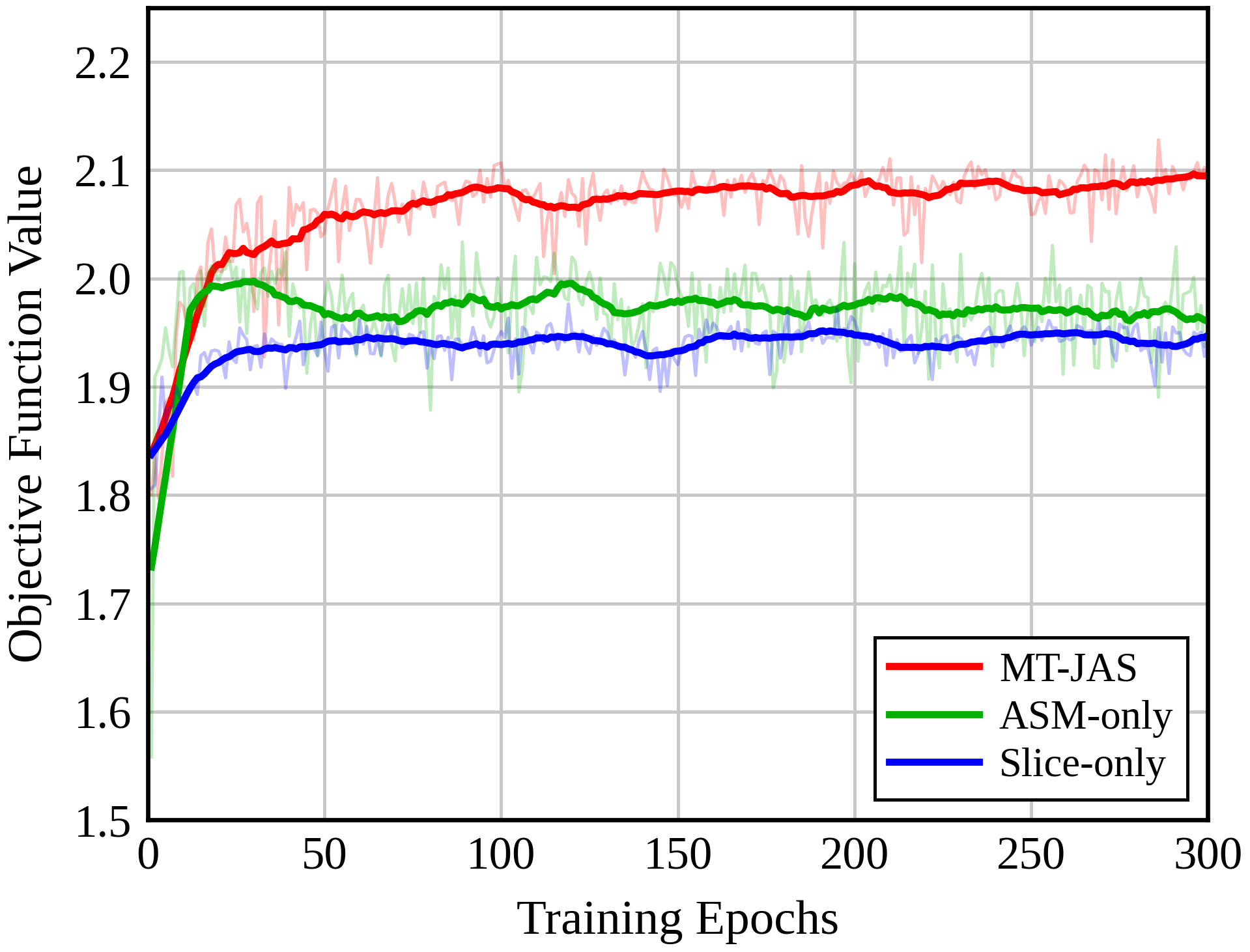}
         \caption{Training curve of objective function for the proposed \ac{MT-JAS} framework and baseline methods}
         \label{fig:oai_convergence_obj}
     \end{subfigure}
     \hfill
     \begin{subfigure}[t]{0.48\linewidth}
         \centering
         \includegraphics[width=\linewidth]{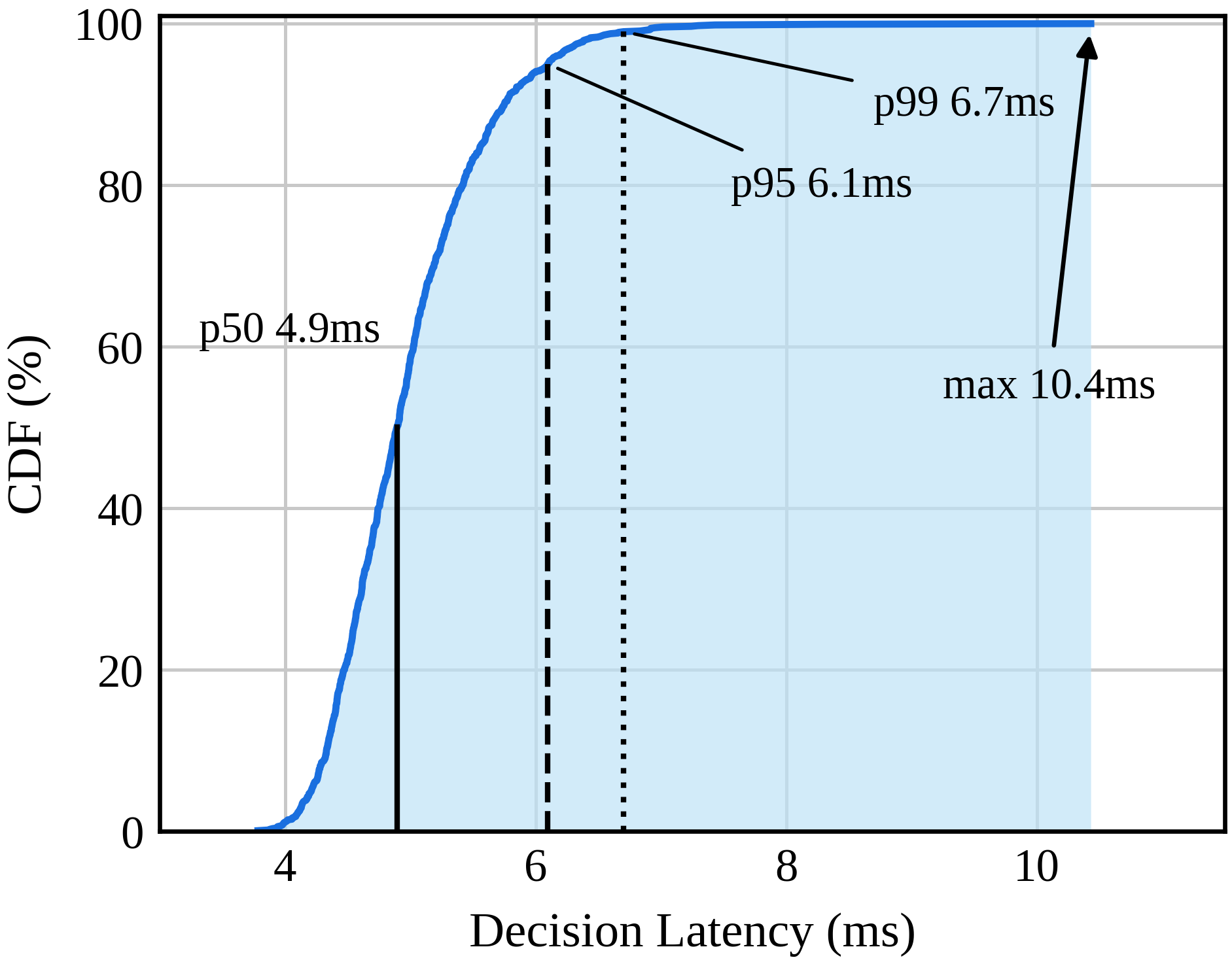}
         \caption{CDF of the end-to-end decision latency of the proposed \ac{MT-JAS} framework.}
         \label{fig:oai_latency_cdf}
     \end{subfigure}
     
     \caption{Implementation evaluation of the proposed \ac{MT-JAS} framework on the OAI/FlexRIC-based \ac{RF}-simulator emulation platform with five \acp{MU}: (a) convergence of the objective function and (b) empirical CDF of the end-to-end decision latency.}
     \label{fig:oai_convergence_analysis_simulator}
\end{figure}

Figure~\ref{fig:oai_convergence_analysis_simulator} evaluates the training convergence and runtime decision latency of the proposed \ac{MT-JAS} framework in the OAI-based \ac{ASM} emulation platform for downlink transmission. As shown in Fig.~\ref{fig:oai_convergence_obj}, all learning-based schemes gradually stabilize as training proceeds. 
In particular, the objective value of \ac{MT-JAS} increases rapidly during the early training stage and becomes relatively stable after approximately 150--200 training epochs. After convergence, \ac{MT-JAS} achieves an objective value of approximately 2.09, compared with approximately 1.94 for the Slice-only scheme and 1.97 for the ASM-only scheme. 
The consistent performance advantage of \ac{MT-JAS} indicates that jointly adapting slice resource allocation and \ac{ASM} decisions remains effective when the proposed controller is integrated with an executable \ac{OAI} protocol stack.


Figure~\ref{fig:oai_latency_cdf} further reports the empirical \ac{CDF} of the end-to-end decision latency of \ac{MT-JAS}, measured from the reception of a \ac{KPM} report at the xApp to the enforcement of the new decisions at the \ac{gNB}. The median decision latency is approximately 4.9~ms, while the 95th and 99th percentiles are approximately 6.1~ms and 6.7~ms, respectively, and the maximum observed latency is approximately 10.4~ms. 
These values are well below the 1 s upper bound of the \ac{near-RT RIC}, and even the worst case occupies only about 5\% of the 200~ms control interval, indicating that the decision staleness introduced by inference and E2 signaling is marginal. 
Notably, the median latency already spans approximately 10 slots of 0.5~ms at the configured 30~kHz \ac{SCS}, and the worst case spans about 21 slots. This confirms that \ac{DRL} inference cannot be executed at the slot level and supports the proposed multi-timescale design, in which the learning agent operates at the larger timescale, while slot-level sleep transitions and \ac{PRB} scheduling are handled by the lightweight \ac{FSM} and \ac{EDF} executors at the smaller timescale. Moreover, since the decision process is decoupled from the packet transmission path, the decision latency does not directly contribute to the per-packet latency of either slice.

\begin{figure}[t]
\centering
\includegraphics[width=0.9\linewidth]{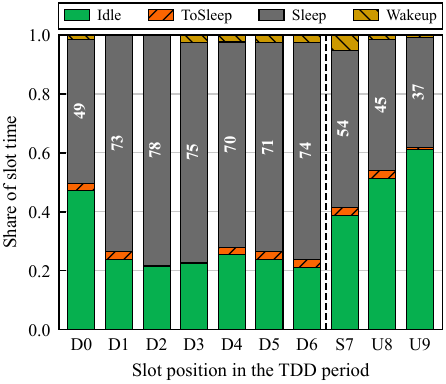}
\caption{\rblue{Share of time in each \ac{RU} state per \ac{TDD} slot position for \ac{MT-JAS} on the OAI/FlexRIC-based \ac{RF}-simulator emulation platform, where the numbers denote the share of sleep states in percent.}}
\label{fig:asm_state}
\end{figure}
\rblue{To provide insight beyond the aggregate energy consumption, we record the time spent by the emulated \ac{RU} in each \ac{FSM} state over a 600~s evaluation of \ac{MT-JAS}. The \ac{RU} stays in the idle state for 33.7\% of the time and in the sleep state for 62.5\%, while deactivation and activation each occupy 1.9\% with 520 deactivations per second. Accordingly, the idle state, the transitions, and the sleep state contribute 0.337, 0.039, and 0.419 to the normalized energy consumption of 0.794, respectively. As shown in Fig.~\ref{fig:asm_state}, the \ac{RU} sleeps for 70--78\% of the time in the downlink slots D1--D6, but only for 49\% in D0 carrying the \ac{SSB} and \ac{SIB1}, and activation peaks in the mixed slot S7 due to the scheduled uplink reception. Consequently, the periodic common signals and uplink occasions in the \ac{TDD} pattern require the \ac{RU} to be activated regularly.}

\section{Conclusions} \label{sec:conclusion}
In this paper, we investigated the challenge of balancing energy consumption and \ac{RSR} requirements in multi-cell \ac{O-RAN} systems. To this end, we proposed \ac{MT-JAS} framework, which jointly controls \ac{ASM} and network slicing across two timescales. At the larger timescale, a transformer-based multi-head \ac{PPO} agent with an adaptive Lagrangian mechanism determines slice resource provisioning and target \ac{ASM} depths of each \ac{RU}. At the smaller timescale, a buffer-aware \ac{FSM} and an \ac{EDF} scheduler support latency-aware packet service while accounting for \ac{ASM} transitions. 
Extensive simulations show that \ac{MT-JAS} improves the trade-off between energy consumption and slice-level \ac{RSR} over decoupled baselines across different traffic loads and user densities in most of the considered settings. 
\rblue{Under the fully loaded interference model, simulation results} further indicate that adaptive \ac{RU} \ac{ASM} can reduce persistent inter-cell interference by decreasing the number of simultaneously active \acp{RU}. 
In addition, experiments on an \ac{OAI}-based emulation platform demonstrate that the proposed controller can operate within the emulated multi-timescale closed loop with millisecond-level decision latency. Future work will extend the evaluation to hardware-based \ac{O-RAN} testbeds, richer traffic traces, and practical multi-cell deployments with physical RU power-state control.
\bibliographystyle{IEEEtran}
\bibliography{Bib/IEEEabrv,Bib/ISCGroup,Bib/StringDefinitions,Bib/bib_LLM}
\end{document}